\documentclass[11pt,a4paper]{article}

\usepackage[utf8]{inputenc}
\usepackage[T1]{fontenc}
\usepackage{lmodern}
\usepackage{amsmath,amssymb,amsthm,mathtools}
\usepackage{geometry}
\usepackage{booktabs}
\usepackage{enumitem}
\usepackage{hyperref}
\usepackage{natbib}
\usepackage{array}
\usepackage{float}
\usepackage{graphicx}

\hypersetup{colorlinks=true,linkcolor=blue,citecolor=blue,urlcolor=blue}

\newtheorem{theorem}{Theorem}
\newtheorem{proposition}{Proposition}
\newtheorem{corollary}{Corollary}

\newtheorem{remark}{Remark}
\newtheorem{definition}{Definition}

\title{Shapley Residual Sharing and Conditional Mean Risk Sharing in Peer-to-Peer Insurance}
\author{
Gian Paolo Clemente$^{1}$,
Jan Dhaene$^{2}$,
Susanna Levantesi$^{3}$,
Gabriella Piscopo$^{4}$\\[0.8em]
{\small $^{1}$ Universit\`a Cattolica del Sacro Cuore, Milan, Italy}\\
{\small $^{2}$ KU Leuven, Leuven, Belgium}\\
{\small $^{3}$ Sapienza University of Rome, Rome, Italy}\\
{\small $^{4}$ University of Naples Federico II, Naples, Italy}
}

\date{June 8, 2026}

\begin{document}

\maketitle

\begin{abstract}
We study the relationship between a covariance-Shapley residual-sharing mechanism for Peer-to-Peer (P2P) insurance and the Conditional Mean Risk Sharing Rule (CMRS). The comparison requires distinguishing the ex-post residual transfer from the terminal cost borne by each participant. In the P2P mechanism considered here, participants pay ex-ante contributions equal to their expected losses, while the aggregate residual surplus or deficit is redistributed ex-post according to fixed covariance-Shapley weights. We show that the resulting terminal cost coincides with CMRS whenever individual conditional means are affine functions of the aggregate loss. This condition holds, in particular, for jointly elliptical loss models with finite second moments. More generally, CMRS has an unrestricted quadratic projection interpretation, whereas the covariance-Shapley mechanism is the corresponding projection when terminal allocations are restricted to the affine class generated by proportional residual sharing. The resulting coefficient is the normalised Shapley value of the variance game and, equivalently, the regression beta of the individual loss on the aggregate loss. Outside the affine framework, the covariance-Shapley terminal cost is therefore the best affine approximation to CMRS within the admissible P2P class. We also introduce a state-dependent cashback representation that implements CMRS exactly and contains the covariance-Shapley rule as its constant-coefficient special case.
\end{abstract}

\section{Introduction}
Peer-to-Peer (P2P) insurance schemes are based on the idea that policyholders jointly finance aggregate losses and redistribute any ex-post surplus or deficit among the members of the pool. A central question is how this residual amount should be allocated in a way that is transparent, economically meaningful, and compatible with the risk-sharing objectives of the pool.

A natural cooperative approach is obtained by defining the coalition value through aggregate variance. In this case, the Shapley value of a participant is proportional to the covariance between her loss and the aggregate portfolio loss. This gives a simple residual-sharing mechanism in which each participant receives or pays a fixed proportion of the realised residual. We refer to this mechanism as the Covariance-Shapley Residual Sharing Rule (CSRS).

A different and more general approach is the Conditional Mean Risk Sharing Rule (CMRS), which allocates to a participant the conditional expectation of the individual loss given the aggregate loss. The CMRS is a state-contingent allocation rule and has a well-established role in decentralised risk-sharing theory (\citealt{DD2012,DenuitRobert2021a,JiaoKouLiuWang2023}). As recalled formally in Section~\ref{sec:cmrs-projection}, CMRS is the unrestricted $L^2$ projection of the individual loss onto the information generated by the aggregate loss, whereas the linear regression rule restricts this projection to the affine class (\citealt{DD2012, DenuitRobert2021a}).

The comparison with a P2P residual-sharing mechanism requires some care. CSRS does not directly allocate the aggregate loss; rather, it redistributes the residual left after ex-ante contributions have been collected. Consequently, the relevant object is the terminal cost borne by each participant. When the ex-ante contribution is equal to the expected individual loss, the CSRS terminal cost is an affine function of the aggregate loss. This naturally leads to a restricted version of the quadratic projection problem, in which the class of admissible terminal allocations is restricted to functions that are affine in the aggregate loss. Within this class, the allocation that minimises the mean squared distance from CMRS is characterised by the covariance-Shapley coefficient.

This observation also clarifies the relationship with the linear-regression interpretation of CMRS discussed by \cite{DenuitRobert2021a}. The contribution of this paper is not to re-establish that conditional expectations are $L^2$ projections or that linear regression provides an affine approximation to CMRS. Rather, we show that, under expected-loss ex-ante contributions, the affine projection is exactly the terminal allocation generated by a
proportional residual-sharing P2P contract. Moreover, its coefficient is exactly the normalised Shapley value of the variance game. This provides an explicit contractual interpretation of the linear counterpart of CMRS.

The paper establishes the exact equivalence between the terminal CSRS cost and CMRS under affine conditional means. Outside this framework, it shows that the normalised covariance-Shapley value is the unique coefficient defining the best affine approximation to CMRS within the class of proportional residual-sharing contracts. The result therefore identifies the covariance-Shapley mechanism as the contractually implementable affine counterpart of CMRS, rather than as a competing unrestricted allocation rule. Finally, it introduces a conditional cashback representation in which the sharing coefficient is allowed to depend on the aggregate-loss state; this representation implements CMRS exactly and reduces to the covariance-Shapley rule under affine conditional means. Numerical experiments illustrate how the approximation error changes from an affine Gaussian benchmark to non-Gaussian, dependent, and tail-dependent collective-risk models.

The remainder of the paper is organised as follows. Section~\ref{sec:literature} reviews the relevant literature and positions the contribution. Section~\ref{sec:onep} introduces the P2P mechanism and the covariance-Shapley rule. Section~\ref{sec:cmrs-projection} presents CMRS and its quadratic projection interpretation. Section~\ref{sec:affine} establishes affine equivalence and the restricted projection result. Section~\ref{sec:reg} gives the regression interpretation of the covariance-Shapley coefficient. Sections~\ref{sec:interpretation} and~\ref{sec:properties} provide the economic interpretation of the mechanism and assess its risk-sharing properties, including the conditions for Pareto optimality. Section~\ref{sec:conditional-cashback} presents the conditional cashback extension that implements CMRS exactly. Section~\ref{sec:limitations} discusses the limitations of the covariance-Shapley approach and possible extensions. Section~\ref{sec:numerical} reports the numerical analysis, and Section~\ref{sec:conclusion} concludes.

\section{Related Literature and Contribution}
\label{sec:literature}

The paper is positioned at the intersection of the literature on cooperative risk sharing, conditional mean risk sharing, and peer-to-peer insurance. We briefly review these fields in order to distinguish the results that are already established from the contribution developed here.

The actuarial literature on risk sharing has a long tradition, dating back at least to the equilibrium analysis of \cite{Borch1962} and subsequent cooperative allocation approaches. In a cooperative setting, the Shapley value of \cite{Shapley1953} provides a canonical allocation principle for distributing a coalition value among participants according to their marginal contributions. These ideas have subsequently been applied to insurance risk allocation and, more recently, to decentralised and peer-to-peer arrangements.

A central benchmark for the present paper is the Conditional Mean Risk Sharing Rule (CMRS). \citet{DD2012} show that allocating to each participant the conditional expectation of her individual loss given the aggregate loss is beneficial in convex order and, under suitable monotonicity conditions on the conditional means, can be Pareto-optimal (see, also, \cite{DDR2022}). More importantly for our purposes, \citet{DenuitRobert2021a} and \citet{DenuitRobert2021b} develop the CMRS framework in the context of peer-to-peer insurance and explicitly relate it to the linear regression rule: the latter is the linear counterpart of CMRS, obtained by restricting admissible risk-sharing functions to affine functions of the aggregate loss. This is the same restriction, from the unrestricted $L^2$ projection of Section~\ref{sec:cmrs-projection} to its affine version, that motivates the covariance-Shapley approach developed below.

The CMRS literature has subsequently developed both theoretical and computational aspects of this allocation rule. \citet{DenuitRobert2023} study the diversification effects generated by CMRS for independent losses and show that, under broad conditions, increasing the size of the pool progressively reduces the risk borne by individual participants. \citet{JiaoKouLiuWang2023} provide an axiomatic characterisation of CMRS in an anonymised risk-sharing framework, emphasising actuarial fairness, risk fairness, risk anonymity, and operational anonymity. More recent work also addresses the computational implementation of CMRS. \citet{BlierWongCossetteMarceau2025} develop efficient methods for evaluating risk allocations, including conditional mean risk-sharing allocations, in large and dependent portfolios, while \citet{BlierWong2026} proposes a Laplace--Stieltjes-transform approach that reduces the computation of CMRS allocations to one-dimensional numerical inversions in a broad class of continuous multivariate models.

Another strand of literature studies the use of risk-sharing principles in peer-to-peer insurance. Earlier contributions discuss the economic and actuarial foundations of P2P insurance. \citet{ClementeMarano2020} analyse the broker model, in which a licensed intermediary organises the pool and manages claims while risk formally remains with participants; \citet{Denuit2020} and \citet{AbdikerimovaFeng2022} study mutual-aid structures in which losses are shared directly among members without an underwriting insurer. These architectural choices, who administers the pool, and how contributions and residuals are collected and redistributed, determine which allocation rules are operationally viable, and motivate our focus on a rule that is directly implementable within a simple two-stage contribution-and-cashback contract. The systematic treatment of risk-sharing rules in \citet{DDR2022} is particularly relevant for the present paper because it compares alternative allocation principles, including CMRS, according to a broad set of structural properties; see also the discussion of the linear-regression counterpart of CMRS above.

The cooperative-game approach has also been used to design transparent cashback and premium-sharing mechanisms in P2P insurance. \citet{CLP2023} propose a cooperative cashback mechanism based on Shapley allocations of residual capital in a broker-based P2P setting. \citet{CLP2024} further develop a cooperative P2P model in which the Shapley value is used to determine the risk-sharing rule and the associated safety loading. Their subsequent work on Shapley risk sharing in P2P insurance considers ex-ante contributions based on a Shapley allocation of a risk measure and provides a broader cooperative framework for P2P risk sharing \citep{CLP2026}. These contributions use the Shapley value to determine cooperative allocations or ex-ante risk-based contributions, whereas the present paper uses the Shapley value of the variance game to determine the coefficients of an ex-post proportional residual-sharing rule and relates these coefficients to CMRS

Recent work also emphasises that the choice of risk-sharing rule becomes particularly relevant in the presence of heterogeneity and extreme losses. \citet{BoonenChiu2026} study P2P risk-sharing schemes with heterogeneous risks and infinite-mean losses, comparing linear and non-linear risk-sharing mechanisms. This literature highlights the importance of distinguishing tractable, implementable linear rules from more flexible state-dependent allocations.

Against this background, our contribution is to connect the covariance-Shapley allocation with the proportional residual-sharing architecture of P2P insurance. The resulting mechanism can be interpreted as the cooperative implementation of the affine counterpart of CMRS: it coincides with CMRS when individual conditional means are affine and otherwise provides the best affine approximation within the proportional residual-sharing class. The conditional cashback extension considered later removes this affine restriction and recovers the full CMRS allocation.

\section{One Period P2P Insurance Model}
\label{sec:onep}
We consider a one period insurance model and abstract from discounting and investment returns. All monetary quantities are expressed in the same terminal monetary units. Equivalently, ex-ante contributions are assumed to be held into an account not invested.

Let $N=\{1,\ldots,n\}$ be the set of policyholders. Each participant $i$ faces a non-negative random loss
$ L_i\in L^2,$
and the aggregate portfolio loss is
\[X=\sum_{i=1}^n L_i.\]

\subsection{Ex-Ante Contributions and Residual Sharing Rule}
In the P2P mechanism considered here, each participant pays an ex-ante contribution equal to the expected value of her individual loss:
\[ h_i=E[L_i]. \]
Therefore, the total amount collected ex ante is
\[A=\sum_{i=1}^n h_i=\sum_{i=1}^n E[L_i]=E[X].\]

After losses are realised, the residual amount is
\[K=A-X=E[X]-X.\]
A positive value of $K$ represents a surplus to be redistributed as cashback, whereas a negative value represents an additional payment to be collected from participants.

We restrict attention to proportional residual sharing rules of the form
\[
K_i=k_iK,
\qquad
\sum_{i=1}^n k_i=1,
\]
where the coefficients $k_i$ are fixed ex ante on the basis of the risk profile of the portfolio.

The terminal cost borne by participant $i$ is
\[
C_i=h_i-K_i.
\]
Using $h_i=E[L_i]$ and $K=E[X]-X$, we obtain
\[
C_i=E[L_i]-k_i(E[X]-X)
=E[L_i]+k_i(X-E[X]).
\]

The comparison with CMRS must therefore be made at the level of terminal costs $C_i$, rather than
residual transfers $K_i$.

\subsection{The covariance-Shapley Residual Sharing Rule (CSRS)}

Consider the variance cooperative game
\[
v(S)=\operatorname{Var}\left(\sum_{j\in S}L_j\right),
\qquad S\subseteq N.
\]
The Shapley value associated with player $i$ in this game is
\[
\phi_i=\operatorname{Cov}(L_i,X).
\]
Normalising by the aggregate variance yields the proportional Shapley residual sharing coefficient
\[
k_i^{Sh}=\frac{\operatorname{Cov}(L_i,X)}{\operatorname{Var}(X)}.
\]
Since
\[
\sum_{i=1}^n\operatorname{Cov}(L_i,X)
=\operatorname{Cov}\left(\sum_{i=1}^n L_i,X\right)
=\operatorname{Var}(X),
\]
we have
\[
\sum_{i=1}^n k_i^{Sh}=1.
\]

The Shapley residual transfer and the corresponding terminal cost are:
\[
K_i^{Sh}=k_i^{Sh}(E[X]-X).
\]
and
\begin{equation}\label{eq:terminal-shapley-cost}
C_i^{Sh}=E[L_i]-K_i^{Sh} =E[L_i]
+\frac{\operatorname{Cov}(L_i,X)}{\operatorname{Var}(X)}(X-E[X]).
\end{equation}

\begin{remark}[Residual transfer versus terminal cost]
The CSRS is an ex-post residual sharing mechanism, whereas CMRS directly allocates the aggregate loss. The appropriate comparison is
consequently between $C_i^{Sh}$ and $E[L_i\mid X]$, not between $K_i^{Sh}$ and $E[L_i\mid X]$.
\end{remark}

\section{CMRS and Quadratic Projection}
\label{sec:cmrs-projection}

The Conditional Mean Risk Sharing Rule allocates to participant $i$ the conditional expectation
\[ C_i^{CM}=E[L_i\mid X]. \]
It satisfies full allocation because
\[\sum_{i=1}^nE[L_i\mid X]=E[X\mid X]=X.\]

The CMRS is generally non-linear in $X$ and exploits the full conditional dependence structure of the individual losses given the aggregate loss.

A fundamental property of CMRS is its quadratic projection interpretation. Under the full-allocation constraint, \citet[Property 4.4]{DD2012} shows that the conditional mean allocation minimises the total expected squared distance between the individual losses and their allocated shares among risk-pooling arrangements measurable with respect to the aggregate loss. In our notation, if $g_i(X)$ denotes the share allocated to participant $i$, then
\begin{equation}
\label{eq:cmrs-global-projection}
\{E[L_i\mid X]\}_{i=1}^n
\in\arg\min_{\{g_i(X)\}}
\sum_{i=1}^n E\left[(L_i-g_i(X))^2\right],
\end{equation}
subject to the full-allocation condition
\[
\sum_{i=1}^n g_i(X)=X.
\]

Thus, CMRS is the unrestricted quadratic projection of the individual losses onto the space of square-integrable functions of $X$, subject to full allocation. The present paper considers a narrower admissible class induced by proportional P2P residual sharing. In that class,
\[g_i(X)=E[L_i]+k_i(X-E[X]),\]
so the problem becomes one of approximating the CMRS allocation by an affine function of the aggregate loss. This restriction is the point at which the covariance-Shapley rule enters.

\section{Affine Equivalence and Restricted Quadratic Projection}
\label{sec:affine}

\begin{definition}[Affine conditional mean]
The conditional mean of $L_i$ is affine in the aggregate loss $X$ if there exist constants $a_i,b_i\in\mathbb{R}$ such that
\[E[L_i\mid X]=a_i+b_iX \quad\text{almost surely}\].
Equivalently,
\[E[L_i\mid X]=E[L_i]+b_i(X-E[X]).\]
\end{definition}

\begin{proposition}[Exact equivalence under affine conditional means]
\label{prop:affine-equivalence}
Suppose that $E[L_i\mid X]$ is affine in $X$. Then
\[E[L_i\mid X]=E[L_i]+\frac{\operatorname{Cov}(L_i,X)}{\operatorname{Var}(X)}(X-E[X]).
\]
Consequently, the terminal cost induced by the CSRS coincides with the CMRS allocation:
\[C_i^{Sh}=E[L_i\mid X]=C_i^{CM}.\]
\end{proposition}

\begin{proof}
If
\[
E[L_i\mid X]=E[L_i]+b_i(X-E[X]),
\]
then multiplying both sides by $X-E[X]$ and taking expectations gives
\[
E\left[(E[L_i\mid X]-E[L_i])(X-E[X])\right]
=b_i\operatorname{Var}(X).
\]
By the tower property,
\[
E\left[(E[L_i\mid X]-E[L_i])(X-E[X])\right]
=\operatorname{Cov}(L_i,X).
\]
Therefore,
\[
b_i=\frac{\operatorname{Cov}(L_i,X)}{\operatorname{Var}(X)}.
\]
Substituting this value into the affine representation yields the result. Comparing with \eqref{eq:terminal-shapley-cost} proves that $C_i^{Sh}=E[L_i\mid X]$.
\end{proof}

\begin{corollary}[Elliptical losses]
If the loss vector is jointly elliptical with finite second moments, then its conditional means are affine whenever the relevant conditional expectations exist.
Hence the terminal CSRS cost coincides with CMRS.\end{corollary}

The previous proposition establishes exact equivalence. Outside the affine case, the natural
question is instead which affine terminal cost is closest to CMRS in quadratic distance.

%\begin{remark}[Practical plausibility]
%The affine conditional mean assumption is plausible when aggregate portfolio risk is driven by approximately linear common factors, as in Gaussian factor models or large diversified portfolios. It is less plausible in portfolios dominated by non-linear dependence, threshold effects, contagion, catastrophe clustering, cyber accumulation or climate related tail dependence. In those cases, the conditional mean $E[L_i\mid X]$ may be non-linear in $X$ and the CSRS should be interpreted as a linear approximation to CMRS.
%\end{remark}

\begin{theorem}[Restricted quadratic projection]
\label{theo:TH1}
For each participant $i$, the coefficient
\[
k_i^{Sh}=\frac{\operatorname{Cov}(L_i,X)}{\operatorname{Var}(X)}
\]
is the unique minimiser of
\begin{equation}
    \min_{k\in\mathbb{R}} \left\|E[L_i\mid X]-E[L_i]-k(X-E[X])\right\|_{L^2}^2.
\end{equation}
Equivalently, the terminal CSRS cost is the best centred affine approximation to the CMRS allocation in $L^2$.
\end{theorem}

\begin{proof}
Set $Y_i=E[L_i\mid X]-E[L_i]$. The orthogonality condition for the projection of $Y_i$ onto the span of $X-E[X]$ is
\[E\left[(Y_i-k(X-E[X]))(X-E[X])\right]=0.\]

Therefore \[k=\frac{E[Y_i(X-E[X])]}{\operatorname{Var}(X)}.\]
By the tower property,
\[ E[Y_i(X-E[X])]
=\operatorname{Cov}(L_i,X), \]
and therefore
\[k=\frac{\operatorname{Cov}(L_i,X)}{\operatorname{Var}(X)}, \] which proves the result.
\end{proof}

The same conclusion can be stated globally. Consider
\[ \min_{k_1,\ldots,k_n}
\sum_{i=1}^n \left\| E[L_i\mid X]-E[L_i]-k_i(X-E[X]) \right\|_{L^2}^2
\]
subject to $\sum_i k_i=1$. The unconstrained minimisers are the covariance-Shapley coefficients, which satisfy the constraint automatically, since $\sum_i k_i^{Sh}=1$. Hence, the proportional residual-sharing mechanism provides the affine restriction of the CMRS quadratic projection obtained by requiring the sharing coefficients to be constant across realisations of the aggregate loss.

\section{Regression Interpretation}
\label{sec:reg}
The Shapley coefficient
\[
k_i^{Sh}=\frac{\operatorname{Cov}(L_i,X)}{\operatorname{Var}(X)}
\]
is also the ordinary least-squares slope in the regression of $L_i$ on the aggregate loss $X$.

Hence 
\[
C_i^{Sh}=E[L_i]+k_i^{Sh}(X-E[X]).
\]
is the fitted value from the linear $L^2$ projection of $L_i$ onto
the span of $1$ and $X$. This connects three interpretations of the same coefficient: it is the normalised Shapley value in the variance game, the regression beta of $L_i$ on $X$, and the slope of the best affine approximation to CMRS.

This relationship is closely connected to the observation in \citet{DenuitRobert2021a} that the linear regression rule can be viewed as the linear counterpart of CMRS. Our contribution is to identify this restricted projection with the terminal allocation generated by the covariance-Shapley P2P mechanism.

\begin{remark}[Interpretation of the contribution]
The quadratic projection property of CMRS and the linear-regression interpretation are not claimed as new results. \cite{DenuitRobert2021a} approach the problem from the CMRS side: they project the individual loss $L_i$ itself onto the affine functions of the aggregate loss $X$, obtaining their linear regression rule.
Theorem~\ref{theo:TH1} reaches the same affine rule from the opposite direction, by projecting the CMRS allocation $E[L_i\mid X]$ rather than $L_i$. Because $L_i-E[L_i\mid X]$ is orthogonal to every function of $X$, the two projection problems share the same affine minimiser, $k_i^{Sh}$. The contribution here is showing that these two routes coincide, and connecting the resulting coefficient explicitly to the variance-game Shapley value and to the proportional P2P residual-sharing
architecture.
\end{remark}

\section{Interpretation: Why the Shapley Mechanism Is a Coherent Approximation to CMRS}
\label{sec:interpretation}

The Shapley mechanism should not be presented as a rule that replaces CMRS. CMRS is the richer and more general state-contingent benchmark: it exploits the full conditional dependence structure of the portfolio and solves the unrestricted quadratic projection problem (Section~\ref{sec:cmrs-projection}). The contribution of the covariance-Shapley mechanism is different in kind: it is the solution of the same projection problem once terminal allocations are restricted to the affine class generated by proportional residual sharing (Theorem~1), and it is, by construction, implementable as a two-stage P2P contract:

\begin{enumerate}
\item participants pay ex-ante contributions $h_i=E[L_i]$;
\item after the realisation of $X$, the aggregate residual $E[X]-X$ is redistributed according to the fixed Shapley covariance weights $k_i^{Sh}$.
\end{enumerate}

\noindent
The resulting terminal cost, $C_i^{Sh}=E[L_i]+k_i^{Sh}(X-E[X])$, coincides exactly with CMRS under affine conditional means (Proposition~1) and remains its best affine approximation otherwise (Theorem~1). This gives the mechanism several concrete advantages over a direct implementation of CMRS.

\paragraph{Contractual implementability and operational simplicity.}
The coefficients $k_i^{Sh}$ are fixed ex ante and do not require estimating the full conditional-mean functions $E[L_i\mid X]$, which may be non-linear and model-dependent. Ex-post settlement only requires observing the aggregate residual, which makes the mechanism straightforward to embed in a P2P contract.

\paragraph{Transparency.}
The rule admits a simple narrative: each policyholder contributes her expected loss initially and then participates in the pool's surplus or deficit in proportion to her contribution to aggregate portfolio risk.

\paragraph{Cooperative fairness.}
The weights arise from the Shapley value of the variance cooperative game, so the residual is allocated according to average marginal contributions to aggregate risk.

\paragraph{Statistical simplicity and regression interpretation.}
As shown in Section~\ref{sec:reg}, $k_i^{Sh}$ is simultaneously the normalised Shapley value, the OLS regression beta of $L_i$ on $X$, and the slope of the best affine approximation to CMRS. The coefficients can therefore be estimated with standard covariance or regression methods.

\paragraph{Consistency with CMRS.}
The rule reproduces CMRS exactly under affine conditional means and remains its (unique) best affine approximation otherwise, by Theorem~1.

Thus, the covariance-Shapley rule is best understood as a second-best, cooperative and implementable mechanism: it preserves the economic content of CMRS's projection problem while restricting attention to a class of contracts that is directly viable for P2P insurance platforms.

\section{Assessment of Properties}
\label{sec:properties}

The properties below are assessed for the terminal Shapley cost
\[ C_i^{Sh}=E[L_i]+k_i^{Sh}(X-E[X]), \qquad k_i^{Sh}=\frac{\operatorname{Cov}(L_i,X)}{\operatorname{Var}(X)},
\]
not for the residual transfer alone, and compared systematically with CMRS.

\subsection{Properties Satisfied by the Terminal Shapley Cost}

\paragraph{Full allocation.}
Immediate from $\sum_i k_i^{Sh}=1$ (Section~3): $\sum_i C_i^{Sh}=X$, exactly as for CMRS.

\paragraph{Ex-ante fairness.}
Taking expectations gives $E[C_i^{Sh}]=E[L_i]$, since $E[X-E[X]]=0$. Each participant pays her expected loss on average.

\paragraph{Symmetry.}
If two participants have the same expected loss and the same covariance with the aggregate loss, they receive the same terminal cost rule.

\paragraph{Positive homogeneity.}
If all losses are scaled by a positive constant, terminal costs scale by the same constant.

\paragraph{CM-consistency under affine conditional means.}
This is precisely Proposition~1: if $E[L_i\mid X]$ is affine in $X$ for every $i$, then $C_i^{Sh}=E[L_i\mid X]$.

\paragraph{Best affine approximation to CMRS.}
By Theorem~1, $C_i^{Sh}$ minimises the $L^2$ distance to CMRS among all affine terminal costs consistent with proportional residual sharing -- a property CMRS trivially satisfies with zero error, since it is the unrestricted optimum of the same projection problem (Section~4).

\paragraph{Pareto optimality.}
A risk-sharing allocation $(C_1,\ldots,C_n)$ is \emph{comonotonic} if there exist non-decreasing functions $g_i:\mathbb{R}\to\mathbb{R}$ with $C_i=g_i(X)$ and $\sum_i g_i(X)=X$. 

A standard comonotonic-improvement result implies that a comonotonic full-allocation rule is Pareto-optimal with respect to convex-order improvements; see \cite{LM1994,DDGR2025}. We use this sufficient condition below for the terminal Shapley allocation\footnote{\cite{DD2012} apply the same comonotonic-improvement argument to the Conditional Mean Risk Sharing Rule. In the present paper, the result is used only as a sufficient condition for Pareto optimality of the terminal Shapley allocation.}.

Since $C_i^{Sh}$ is affine, $g_i(x)=E[L_i]+k_i^{Sh}(x-E[X])$ is non-decreasing, i.e., the allocation is comonotonic, if and only if $k_i^{Sh}\ge0$ for every $i$. Together with full allocation, this implies the following sufficient condition:
\begin{itemize}
\item[(i)] if $k_i^{Sh}\ge0$ for all $i$, the terminal Shapley allocation is comonotonic and fully allocating, and is therefore Pareto-optimal with respect to convex order improvements under the standard assumptions of the comonotonic-improvement result;
\item[(ii)] if, in addition, conditional expectations are affine in $X$, then $C_i^{Sh}=E[L_i\mid X]$ (Proposition~1), so the allocation is, in particular, Pareto optimal as an implementation of CMRS itself, in the sense of \cite{DD2012}.
\end{itemize}
Condition (i) is the operationally relevant one: it depends only on second moments and does not require the -- generally unverifiable -- affine conditional mean assumption. From an actuarial standpoint, $k_i^{Sh}\ge0$ simply requires that no participant acts as a hedge for the aggregate portfolio: her losses tend to be larger when the whole portfolio's losses are larger. A negative coefficient breaks comonotonicity and, with it, the direct application of the Pareto-optimality argument.

\subsection{Properties Requiring Caution}

\paragraph{Monotonicity.}
CMRS is non-decreasing as a function of the aggregate loss whenever the conditional mean functions admit non-decreasing versions. The Shapley terminal cost is affine in $X$ and is non-decreasing whenever $k_i^{Sh}\ge0$. If some covariance-Shapley coefficient is negative, this monotonicity property is not guaranteed.

\paragraph{Law invariance.}
CMRS is law-invariant in the sense that it depends on the conditional distribution of losses given $X$. The Shapley rule depends only on second moments and therefore cannot distinguish portfolios with the same covariance structure but different non-linear dependence. Hence strong law invariance is not generally satisfied by the covariance rule.

\paragraph{Comonotonic additivity.}
CMRS is compatible with comonotonic structures. The covariance-Shapley rule does not generally preserve comonotonic additivity, because covariance is insensitive to some non-linear dependence structures.

\paragraph{Tail sensitivity.}
CMRS may capture non-linear and tail dependence through conditional expectations. The Shapley covariance rule captures only linear dependence with the aggregate loss. Therefore, it may fail to capture additional state-dependent allocation effects arising from non-linear or tail dependence.

\subsection{Summary Table}

\begin{center}
\begin{table}[!h]
\centering
\caption{Summary Table}
\label{tab:summary}

\begin{tabular}{p{0.36\textwidth}p{0.29\textwidth}p{0.25\textwidth}}
\toprule
Property & Terminal Shapley cost & CMRS \\
\midrule
Full allocation & Yes & Yes \\
Ex-ante fairness & Yes & Yes \\
Symmetry & Yes & Yes \\
Positive homogeneity & Yes & Yes \\
CM-consistency & Under affine conditional means & Yes by definition \\
Best affine approximation to CMRS & Yes (Theorem~1) & Yes, trivially (unrestricted optimum) \\
Pareto optimality & Sufficient condition:
$k_i^{Sh}\ge0$ for all $i$ & Under standard comonotonicity conditions \\
Monotonicity & Not in general & Yes \\
Law invariance & Weak / second-moment based & Yes \\
Comonotonic additivity & Not in general & Yes \\
Tail sensitivity & Limited & Stronger \\
Linear implementability & High & Not necessarily \\
\bottomrule
\end{tabular}
\end{table}
\end{center}

\section{A State-Dependent Conditional Cashback Representation of CMRS}
\label{sec:conditional-cashback}

Sections~\ref{sec:affine}--\ref{sec:properties} characterise the covariance-Shapley coefficient as the optimal constant-coefficient (affine) approximation to CMRS within the P2P proportional residual-sharing class. A natural question is whether the same two-stage architecture, based on ex-ante contributions plus ex-post residual redistribution, can be extended to reproduce CMRS exactly, rather than only approximate it. This section shows that it can, provided the sharing coefficient is allowed to depend on the realised aggregate-loss state.

\subsection{A Conditional Shapley Cashback Rule}

The previous analysis suggests a natural extension of the proportional Shapley cashback mechanism.

In the classical framework, the residual $K=E[X]-X$
is redistributed through constant coefficients $K_i=k_i K$, where
\[k_i=\frac{\operatorname{Cov}(L_i,X)}{\operatorname{Var}(X)}.\]

The coefficients are determined ex ante and remain fixed independently of the realised aggregate loss.

The comparison with the Conditional Mean Risk Sharing Rule suggests replacing the constant coefficients by state-dependent participation functions.

Assume that ex-ante contributions satisfy $h_i=E[L_i]$.
The terminal cost of participant $i$ is $C_i=h_i-K_i.$

Suppose that the objective is to reproduce exactly the conditional mean allocation $C_i=E[L_i|X].$ Then the corresponding cashback must satisfy
$K_i= E[L_i]-E[L_i|X].$

Summing over all participants gives
\[\sum_{i=1}^nK_i = \sum_{i=1}^nE[L_i] -
\sum_{i=1}^nE[L_i|X] = E[X]-X = K,\]
showing that the rule is feasible and redistributes exactly the realised residual.

Consequently, whenever $X\neq E[X]$, we may write
\[
K_i=k_i(X)K, \qquad
k_i(X)=\frac{E[L_i]-E[L_i|X]}{E[X]-X}.
\]
At states for which $X=E[X]$, both the aggregate residual and the individual cashback are zero. Hence, the coefficient $k_i(E[X])$ is not identified by this representation and may be assigned arbitrarily without affecting the terminal allocation.

The resulting mechanism preserves the operational interpretation of the original P2P model while allowing the redistribution weights to adapt to the realised aggregate loss.

The following result establishes the relationship with the covariance-Shapley rule.

\medskip

\noindent
\begin{proposition}
Suppose that, almost surely, $E[L_i|X]=E[L_i]+\beta_i(X-E[X]),$
where $\beta_i$ is the affine slope of the affine conditional mean.

Then, for every state such that $X\neq E[X]$, $k_i(X)=\beta_i.$ Since
\[
\beta_i=\frac{\operatorname{Cov}(L_i,X)}{\operatorname{Var}(X)},
\]
the state-dependent cashback representation reduces to the constant covariance-Shapley coefficient.
\end{proposition}

Therefore, the covariance-Shapley rule can be interpreted as the constant-coefficient member of a broader family of conditional cashback mechanisms.

The proposed extension preserves the two-stage architecture of Peer-to-Peer insurance systems: participants contribute their expected losses ex ante, while the realised surplus or deficit is redistributed ex post through state-dependent participation coefficients.

The classical covariance-Shapley rule emerges whenever conditional expectations are affine, whereas non-linear conditional structures generate endogenous state-dependent cashback coefficients capable of capturing tail dependence and non-linear systemic effects.

This interpretation places the covariance-Shapley rule within a much richer class of decentralised residual-sharing mechanisms and identifies it as the linear benchmark of a conditional-information framework.

\subsection{Relation with the Conditional Mean Risk Sharing Rule}

The cashback rule
\[K_i^{CM}=E[L_i]-E[L_i|X] \]
should not be interpreted as a new allocation principle.

Rather, it is simply the cashback representation of the Conditional Mean Risk Sharing Rule (CMRS).

Indeed, under the two-stage P2P mechanism considered in this paper, participants first contribute
\[h_i=E[L_i]\]

and subsequently receive a cashback (or make an additional payment) equal to \(K_i\).

The resulting terminal cost is therefore
\[C_i=h_i-K_i.\]

Substituting the above expression yields

\[C_i=E[L_i]-\Big(E[L_i]-E[L_i|X]\Big)=E[L_i|X].\]

Hence, the induced terminal allocation coincides exactly with the CMRS allocation.

Moreover,

\[\sum_{i=1}^{n}K_i^{CM}=\sum_{i=1}^{n}E[L_i]-\sum_{i=1}^{n}E[L_i|X]=E[X]-X,\]

showing that the rule redistributes exactly the aggregate residual generated by the P2P pool.

Consequently, the conditional cashback mechanism provides a decentralised implementation of CMRS within the residual-sharing framework considered in this paper. It should be viewed as a contractual representation of CMRS, rather than as a new risk-sharing principle.

\section{Limitations and Possible Extensions}
\label{sec:limitations}

The covariance-Shapley rule is limited by its reliance on second moments. It is best suited to portfolios in which aggregate dependence is approximately linear. In the presence of strong non-linear dependence, tail dependence or contagion effects, CMRS -- or its exact conditional cashback implementation of Section~\ref{sec:conditional-cashback} -- remains the more appropriate benchmark.

A natural direction for future work is to construct cooperative games directly from conditional expectations rather than variances. For instance, one may define conditional-information games of the form
\[ v^{CI}(S)=\operatorname{Var}(E[X\mid X_S]), \qquad X_S=\sum_{j\in S}L_j,
\]
where $v^{CI}(S)$ measures the amount of aggregate variability explained by the information generated by coalition $S$. Applying the Shapley operator to such games would allocate predictive relevance rather than variance contribution, potentially yielding a cooperative counterpart closer to the non-linear structure of CMRS. We leave the development of this extension to future research.

\section{Numerical Illustration}
\label{sec:numerical}

This section provides a numerical illustration of the relationship between the covariance-Shapley rule and the Conditional Mean Risk Sharing rule (CMRS). The objective is threefold. First, we verify the exact coincidence between the terminal Shapley cost and CMRS when individual conditional expectations are affine functions of the aggregate loss. Second, we investigate how this equivalence is affected when losses are generated by a non-elliptical collective risk model. Third, we illustrate the conditional cashback extension and show how state-dependent sharing coefficients naturally generalise the classical covariance-Shapley rule.

The numerical analysis is organised around a sequence of increasingly rich dependence structures. In the first scenario, we consider a Gaussian benchmark. This setting is used only as a validation exercise, since conditional expectations are affine and the theoretical equivalence between the two rules holds exactly. In the second scenario, we move to a collective risk model with compound Poisson-lognormal individual losses and independent policyholders. This allows us to isolate the effect of non-elliptical marginal loss distributions. In the third scenario, we introduce a common systematic component affecting claim frequencies, thus generating dependence among policyholders. Finally, in the fourth scenario, we enrich the collective model with a tail-dependent component, in order to assess the behaviour of the allocation rules under extreme aggregate losses.

Throughout the numerical analysis, the comparison is carried out at the level of terminal costs. For each policyholder \(i\), the Shapley mechanism is implemented as a two-stage residual-sharing contract. At inception, the policyholder pays an ex-ante contribution $h_i$ equal to her expected loss. After the realisation of the aggregate portfolio loss $X,$
the residual amount $K$ is redistributed according to the covariance-Shapley coefficients $k_i^{Sh} = \frac{\operatorname{Cov}(L_i,X)}{\operatorname{Var}(X)}$.

The corresponding terminal Shapley cost is therefore
\[C_i^{Sh}=\mathbb{E}[L_i]+ k_i^{Sh}\bigl(X-\mathbb{E}[X]\bigr). \]
This terminal cost is compared with the CMRS allocation,
\[C_i^{CM} = \mathbb{E}[L_i\mid X].\]
The relevant discrepancy is consequently measured by comparing \(C_i^{Sh}\) and \(C_i^{CM}\), rather than by comparing the residual transfers themselves.

For each scenario, we compute the policyholder level root mean squared error
\[\operatorname{RMSE}_i=\left(\frac{1}{R}\sum_{r=1}^R\left(
C_{i,r}^{Sh}-C_{i,r}^{CM}\right)^2\right)^{1/2},\]
where \(R\) denotes the number of simulations. We also report aggregate error measures across the portfolio and, when relevant, tail errors computed conditionally on large realisations of the aggregate loss \(X\). These quantities allow us to distinguish between approximation errors that are spread across the entire distribution and errors that mainly arise in adverse portfolio states.

In the non-affine scenarios, the conditional mean \(\mathbb{E}[L_i\mid X]\) is estimated nonparametrically from an independent Monte Carlo sample. The estimation method and its tuning parameters are reported below. This estimated conditional mean is used as a numerical
approximation to CMRS and should therefore be distinguished from the exact theoretical CMRS allocation. The Shapley allocation, by contrast, remains linear in the aggregate loss and depends only on second-order quantities. Hence, the numerical comparison quantifies the loss of accuracy associated with restricting the residual-sharing mechanism to constant covariance-based coefficients.

\subsection{Collective Risk Model}
\label{subsec:collective-risk-model}

The non-Gaussian scenarios are based on a collective risk model for a portfolio of motor own-damage insurance policies consisting of $100$ policyholders. The portfolio operates under a peer-to-peer scheme combining upfront contributions with a potential ex-post cashback mechanism. Individual policyholder losses are modelled through a frequency-severity framework.

Let \(NC_i\) denote the number of claims reported by policyholder \(i\), and let \(Z_{i,h}\) denote the corresponding claim severity for claim \(h\). The individual aggregate loss is defined as
\[ L_i = \sum_{h=1}^{NC_i} Z_{i,h}, \qquad i=1,\dots,n.\]

The aggregate portfolio loss is
\[X = \sum_{i=1}^n L_i.\]

Individual claim frequencies are heterogeneous across policyholders. For each policyholder, the baseline frequency parameter is drawn from a Beta distribution,
\[
f_i \sim \operatorname{Beta}(\alpha,\beta),
\]
calibrated to have mean \(0.05\) and variance \(0.01\). 
The vector of frequencies is generated once at the beginning of the simulation and is then kept fixed across Monte Carlo replications, so that \(f_i\) represents observed heterogeneity across policyholders.

Claim severities are modelled as independent lognormal random variables,
\[
Z_{i,h} \sim \operatorname{LogNormal}(\mu_Z,\sigma_Z),
\]
with parameters calibrated by the method of moments. We impose a mean severity equal to \(2{,}000\) and a standard deviation equal to \(4{,}000\). The corresponding coefficient of variation is therefore equal to \(2\), which generates a skewed severity distribution consistent with empirical non-life insurance losses.

In the independent collective risk scenario, the number of claims is generated as
\[NC_i \sim \operatorname{Poisson}(f_i Q_i).\]
where, for each policyholder, the r.v. $Q_i$ are obtained independently from a Gamma distribution with mean equal to 1 and standard deviation equal to 0.05. The variables
$Q_i$ are also independent of the claim severities. This specification introduces idiosyncratic frequency variation while preserving independence across policyholders and isolates the effect of non-Gaussian, compound Poisson-lognormal marginal losses.

To introduce dependence, we consider a systematic risk component represented by a common random variable \(Q\), affecting all policyholders simultaneously. Conditional on \(Q\), claim counts are generated as
\[
NC_i \mid Q \sim \operatorname{Poisson}(f_i Q).
\]
The common factor is assumed to follow a Gamma distribution,
\[
Q \sim \operatorname{Gamma}(\kappa,\theta),
\]
with
\[
\mathbb{E}[Q] = \kappa\theta = 1,
\qquad
\operatorname{Var}(Q) = \kappa\theta^2 = 0.0025.
\]
These conditions imply
\[
\kappa = 400,
\qquad
\theta = 0.0025.
\]
The factor \(Q\) introduces positive dependence across policyholders through claim frequencies while preserving the expected frequency level.

Finally, to study tail effects, we consider an additional extreme-loss component. We introduce a common shock that generates an additional loss component affecting all policyholders simultaneously. This scenario is designed to generate stronger dependence primarily in adverse aggregate-loss states, thereby allowing us to assess whether constant covariance-Shapley coefficients adequately capture the state-dependent redistribution implied by CMRS in the upper tail of the portfolio loss distribution. The component is calibrated so as to preserve the marginal calibration of the baseline model while increasing dependence in adverse aggregate-loss states.

\subsection{Allocation Rules Compared}
\label{subsec:allocation-rules-compared}

For each simulated portfolio outcome, we compare three allocation mechanisms.

The first is the classical covariance-Shapley rule, which redistributes the aggregate residual \(K=\mathbb{E}[X]-X\) through constant coefficients \(k_i^{Sh}\). The induced terminal cost is
$C_i^{Sh}$. The second is the CMRS allocation $C_i^{CM}$
which represents the full conditional benchmark.
The third is the conditional cashback implementation of CMRS. Under the same two-stage P2P architecture, the cashback assigned to policyholder \(i\) is
\[ K_i^{CM} =\mathbb{E}[L_i] - \mathbb{E}[L_i\mid X].\]
Equivalently, whenever \(X\neq \mathbb{E}[X]\), this can be written as \[ K_i^{CM} = k_i(X)K, \]
where
\[k_i(X)=\frac{\mathbb{E}[L_i]-\mathbb{E}[L_i\mid X]}
{\mathbb{E}[X]-X}. \]

The functions \(k_i(X)\) are state-dependent cashback coefficients. Under affine conditional expectations they collapse to the constant covariance-Shapley coefficients,
\[ k_i(X)=k_i^{Sh}. \]
Outside the affine framework, they provide a non-linear generalisation of the Shapley rule and reveal how the residual-sharing weights should change across aggregate-loss states in order to reproduce CMRS exactly.

The numerical results therefore focus on two complementary objects. First, we compare \(C_i^{Sh}\) and \(C_i^{CM}\) to quantify the approximation error of the covariance-Shapley mechanism. Second, we analyse the state-dependent coefficients \(k_i(X)\) and compare them with the constant coefficients \(k_i^{Sh}\). This second comparison illustrates the proposed conditional cashback extension and highlights the role of non-linear dependence and tail effects in residual-sharing mechanisms.

\subsection{Scenario A: Affine Gaussian Benchmark}
\label{subsec:scenario-a}

The first scenario is designed as a validation benchmark. We consider a Gaussian loss vector \[L=(L_1,\dots,L_n),\]
with finite second moments, based on the exact moments derived with the parameters defined in the previous Section. The aggregate portfolio loss $X$ is then derived assuming a correlation of 0.25 among the policyholders.
In this setting, individual conditional expectations are affine functions of the aggregate loss. Therefore, for each policyholder \(i\), \[\mathbb{E}[L_i\mid X]=
\mathbb{E}[L_i]+
\frac{\operatorname{Cov}(L_i,X)}{\operatorname{Var}(X)}
\left(X-\mathbb{E}[X]\right).
\]
Consequently, the CMRS allocation coincides with the terminal cost generated by the covariance-Shapley rule:
\[C_i^{CM}=\mathbb{E}[L_i\mid X]=C_i^{Sh}.\]

The numerical experiment verifies this equivalence by simulating the Gaussian portfolio using one million Monte Carlo replications and computing, for each realisation, both the Shapley terminal cost and the CMRS allocation.

Table~\ref{tab:scenario-a-summary} reports the main aggregate quantities obtained in the simulation. The mean aggregate loss is roughly EUR $10,000$, while the coefficient of variation (CV) of the aggregate loss is \(3.39\). The global RMSE between the Shapley terminal cost and the estimated CMRS allocation is \(0.92\). This small discrepancy is attributable to Monte Carlo estimation error and tends to zero as the number of replications increases.

\begin{table}[!h]
\centering
\caption{Scenario A: affine Gaussian benchmark.}
\label{tab:scenario-a-summary}
\begin{tabular}{lccc}
\hline
Scenario & Mean of \(X\) & Variability coefficient of \(X\) & Global RMSE \\
\hline
Affine Gaussian & \(9{,}995.62\) & \(3{.}39\) & \(0.9238\) \\
\hline
\end{tabular}
\end{table}

\begin{figure}[!h]
\centering
\includegraphics[width=0.85\textwidth]{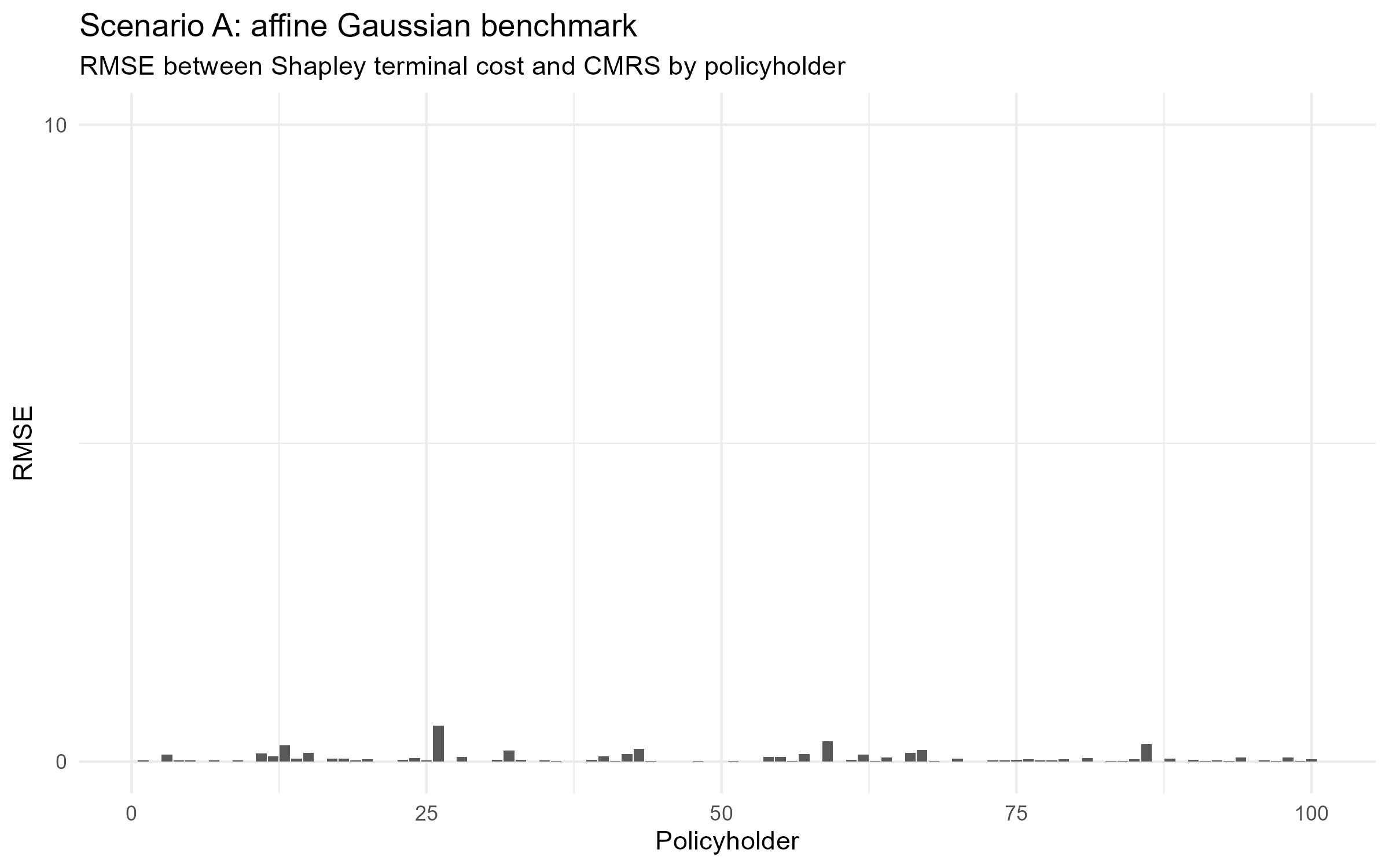}
\caption{Scenario A: RMSE between Shapley terminal cost and CMRS by policyholder.}
\label{fig:scenario-a-rmse-policyholder}
\end{figure}

Figure~\ref{fig:scenario-a-rmse-policyholder} reports the RMSE by policyholder. The errors are concentrated close to zero for all policyholders. The small residual deviations are due to Monte Carlo estimation of the covariance coefficients and do not reflect a failure of the theoretical equivalence. As the number of simulations increases, these numerical discrepancies decrease.

\begin{figure}[!h]
\centering
\includegraphics[width=0.85\textwidth]{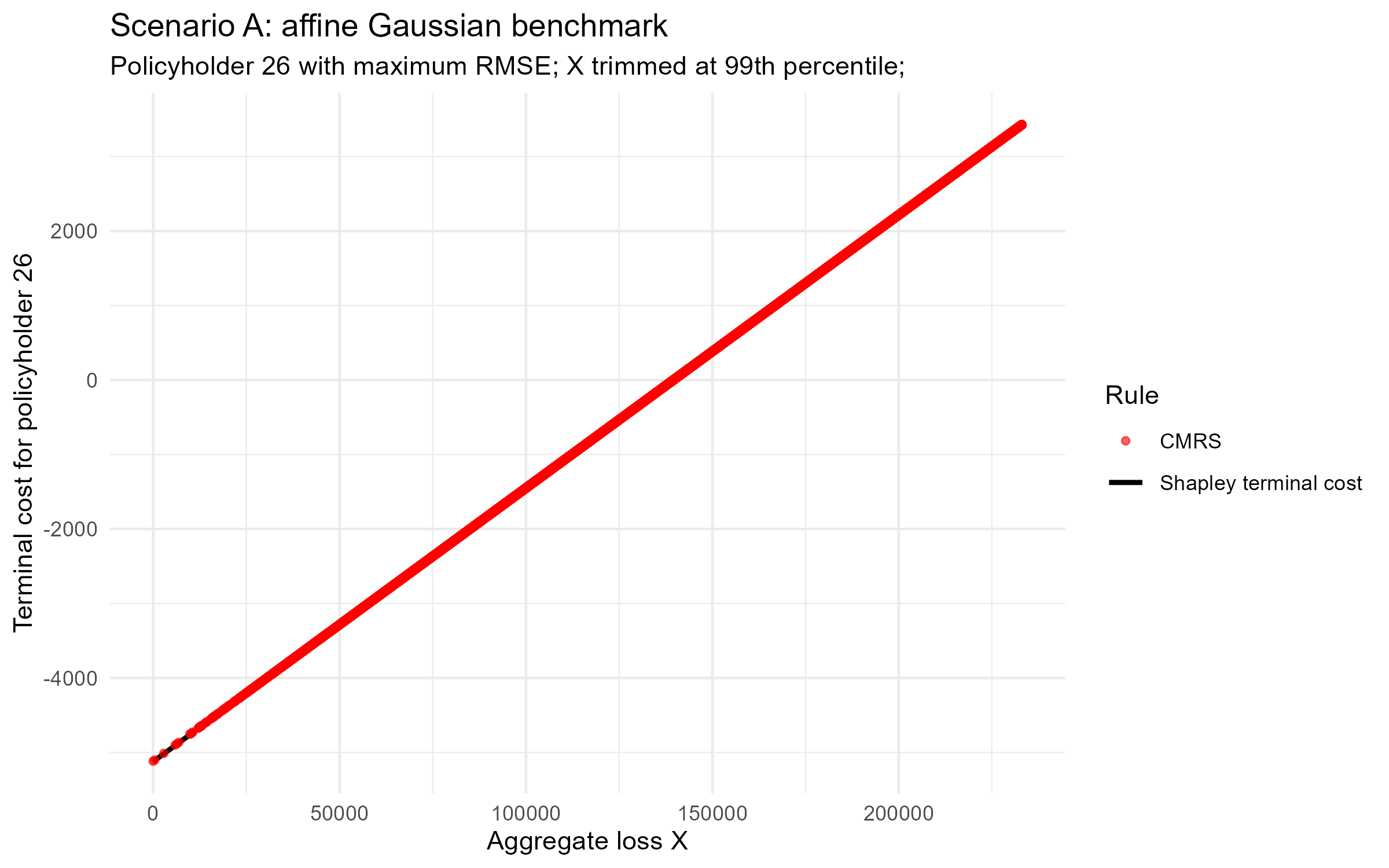}
\caption{Scenario A: Shapley terminal cost and CMRS for a selected policyholder.}
\label{fig:scenario-a-single-policyholder}
\end{figure}

To provide a more direct visual comparison, Figure~\ref{fig:scenario-a-single-policyholder} displays the Shapley terminal cost and the CMRS allocation for a selected policyholder, with the maximum RMSE, as functions of the aggregate loss. The two curves are essentially overlapping, confirming the affine conditional mean result at the level of simulated portfolio states.

This benchmark confirms the theoretical result: under affine conditional expectations, and in particular under Gaussian losses, the covariance-Shapley rule exactly reproduces the CMRS allocation at the level of terminal costs. The Gaussian scenario therefore provides a useful validation step before considering non-elliptical collective risk models, where the conditional mean is no longer affine and the covariance-Shapley mechanism becomes a linear approximation to CMRS.

\subsection{Scenario B: Independent Compound Poisson-Lognormal Losses}
\label{subsec:scenario-b}

The second scenario replaces the affine Gaussian benchmark with an independent collective risk model. The purpose is to isolate the effect of non-elliptical marginal loss distributions while keeping policyholders mutually independent. Individual losses are generated according to a compound Poisson-lognormal model. Unlike the Gaussian benchmark, the compound Poisson-lognormal model does not imply affine conditional expectations. The Shapley terminal cost remains an affine function of the aggregate loss,
while the CMRS allocation approximated nonparametrically from an independent Monte Carlo sample of the conditional relationship between individual losses and the aggregate portfolio loss.

Table~\ref{tab:scenario-b-summary} reports the main aggregate statistics. The simulated mean of the aggregate loss is close to the value obtained in the Gaussian benchmark. However, the shape of the aggregate distribution is substantially different. The coefficient of variation is equal to \(0.9980\), and the skewness is equal to \(5.08\). These values reflect the combined effect of claim-count discreteness, the independence within policyholders and right-skewed lognormal severities. The global RMSE between the Shapley terminal cost and the CMRS benchmark is equal to \(47.50\), confirming that the exact equivalence observed in the affine Gaussian setting no longer holds.

\begin{table}[!h]
\centering
\caption{Scenario B: independent compound Poisson-lognormal losses.}
\label{tab:scenario-b-summary}
\begin{tabular}{lcccc}
\hline
Scenario & Mean of \(X\) & CV of \(X\) & Skewness of \(X\) & Global RMSE \\
\hline
Indep. Comp. Poisson-lognormal
& \(9{,}993.68\)
& \(1.00\)
& \(5.08\)
& \(47.50\) \\
\hline
\end{tabular}
\end{table}

\begin{figure}[H]
\centering
\includegraphics[width=0.85\textwidth]{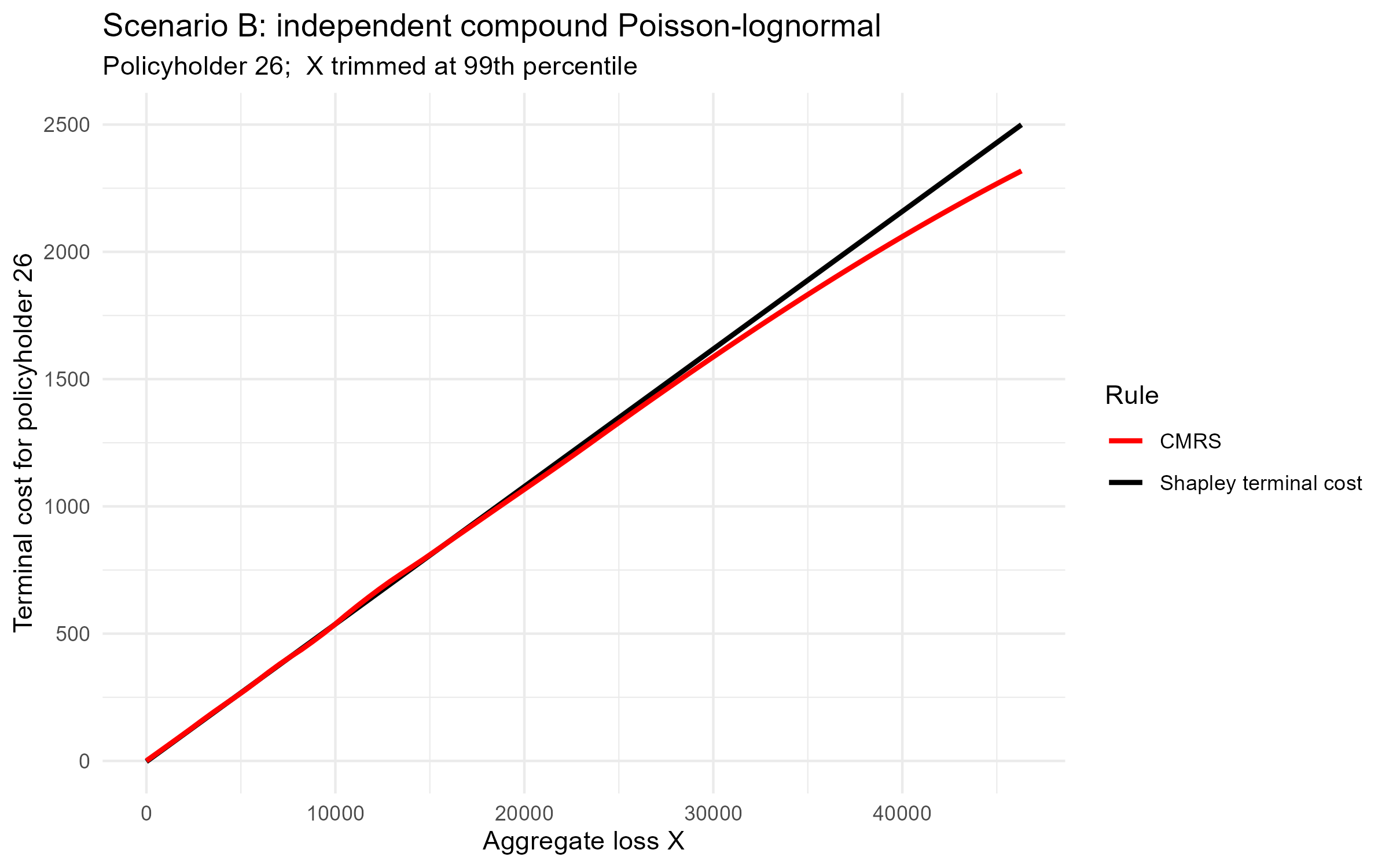}
\caption{Scenario B: Shapley terminal cost and CMRS for a selected policyholder.}
\label{fig:scenario-b-single-policyholder}
\end{figure}

Figure~\ref{fig:scenario-b-single-policyholder} compares the Shapley terminal cost and the estimated CMRS allocation for the selected policyholder already considered in the Gaussian benchmark. The Shapley terminal cost is represented by a straight line because it depends on the aggregate loss only through the constant covariance coefficient \(k_i^{Sh}\). The CMRS allocation, instead, is obtained from the conditional mean of the individual loss given the aggregate loss. The two curves remain close over a large part of the aggregate loss distribution, indicating that the Shapley rule captures the dominant linear component of the conditional allocation. However, the difference becomes more visible for larger values of \(X\), where the non-Gaussian and right-skewed nature of the collective risk model is more relevant.

\begin{figure}[H]
\centering
\includegraphics[width=0.85\textwidth]{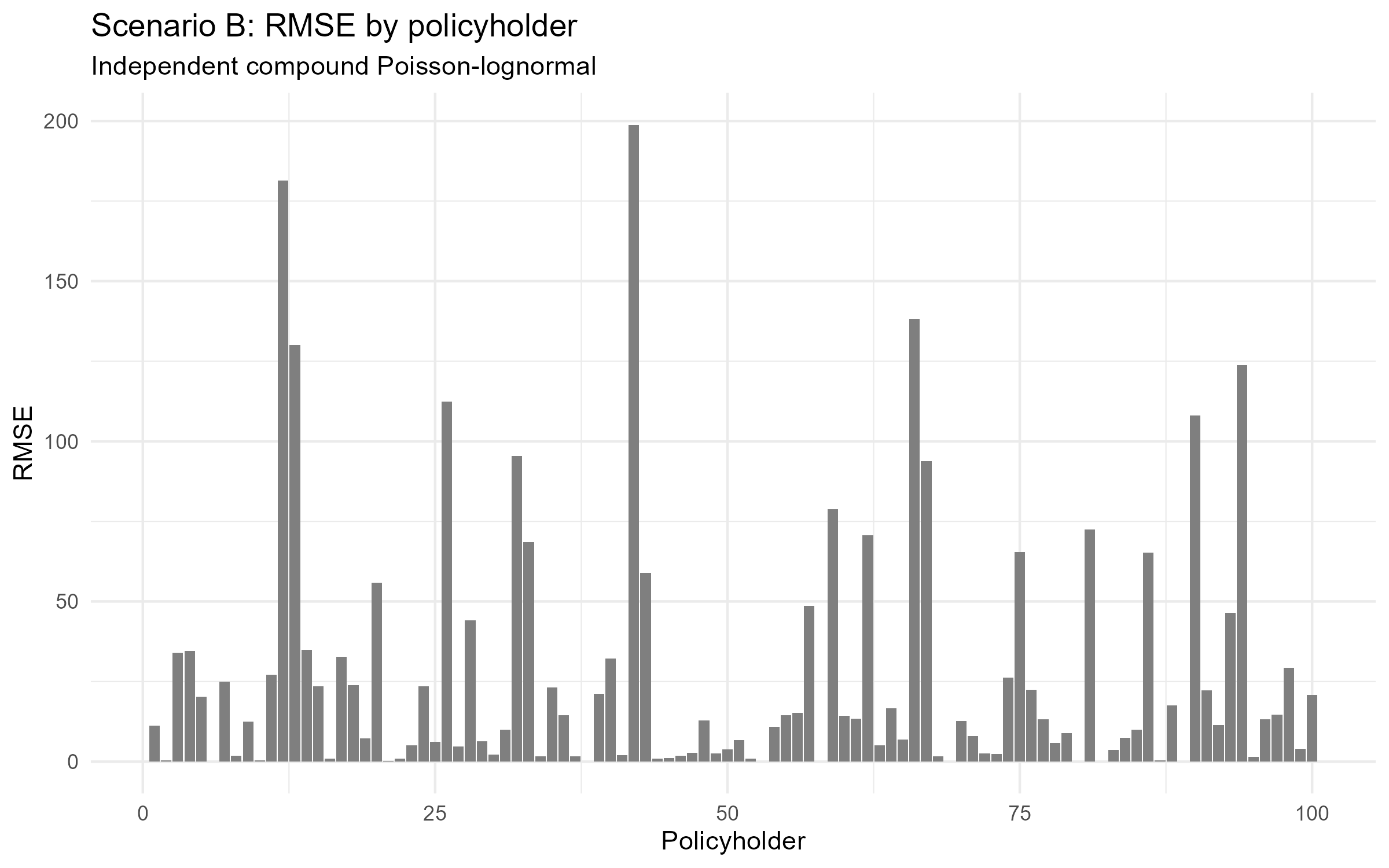}
\caption{Scenario B: RMSE between Shapley terminal cost and CMRS by policyholder.}
\label{fig:scenario-b-rmse-policyholder}
\end{figure}

The policyholder-level errors are reported in Figure~\ref{fig:scenario-b-rmse-policyholder}. The RMSE is not homogeneous across the portfolio. Many policyholders display small approximation errors, while a smaller subset exhibits substantially larger values. The distribution of the absolute RMSE confirms this heterogeneity: the median RMSE is \(12.56\), the mean is \(26.93\), the third quartile is \(30.08\), and the maximum value is \(198.84\). Hence, the global RMSE is influenced by a limited number of policyholders for whom the linear Shapley approximation deviates more from the CMRS benchmark.

\begin{figure}[!h]
\centering
\includegraphics[width=0.85\textwidth]{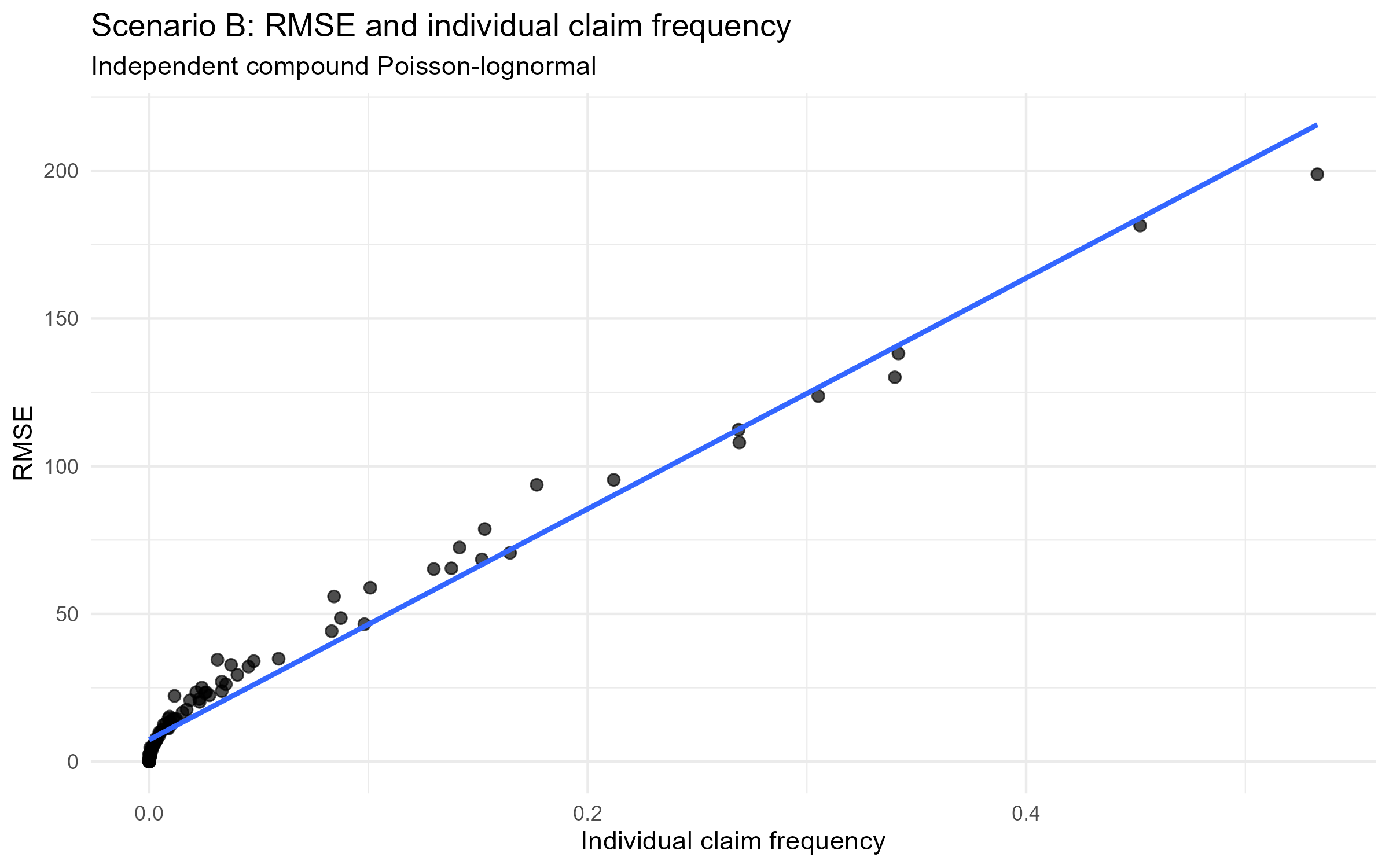}
\caption{Scenario B: relationship between policyholder-level RMSE and individual claim frequency.}
\label{fig:scenario-b-rmse-frequency}
\end{figure}

This pattern is mainly explained by the heterogeneity in individual claim frequencies. Figure~\ref{fig:scenario-b-rmse-frequency} plots the policyholder-level RMSE against the individual claim frequency \(f_i\). The figure shows a clear increasing relationship between the two quantities. Policyholders with low claim frequencies tend to have small approximation errors, whereas the largest RMSE values are associated with the highest-frequency participants. In particular, the maximum RMSE is observed for the policyholder with the largest claim frequency, approximately equal to \(0.53\), compared with an average portfolio frequency of about \(0.05\).

This evidence has a natural actuarial interpretation. In the compound Poisson-lognormal model, the expected individual loss is proportional to the claim frequency:
\[
\mathbb{E}[L_i] = f_i \mathbb{E}[Z].
\]
Therefore, a policyholder with frequency \(0.53\) has an expected loss more than ten times larger than that of an average participant with frequency close to \(0.05\). Since the RMSE is measured in monetary units, larger absolute errors are naturally associated with policyholders having larger expected losses and stronger contributions to the aggregate portfolio loss.

To separate scale effects from approximation effects, we also consider the relative RMSE,
\[\operatorname{rRMSE}_i=\frac{\operatorname{RMSE}_i}{\mathbb{E}[L_i]}.\]
The median relative RMSE is \(0.734\), while the first and third quartiles are \(0.365\) and \(2.862\), respectively. This confirms that the approximation error is not uniform across policyholders. For a substantial part of the portfolio, the Shapley rule remains relatively close to CMRS compared with the scale of the individual expected loss. At the same time, some low-scale or highly non-linear risks display larger relative deviations. The maximum relative RMSE is \(31.61\), reflecting the presence of policyholders for which the conditional allocation is particularly difficult to approximate by a single covariance coefficient. Five relative RMSE values are not defined because the corresponding expected losses are zero or numerically negligible.

The larger errors observed for high-frequency policyholders do not indicate a failure of the numerical procedure. Rather, they reflect the fact that these participants contribute more systematically to the aggregate loss \(X\). Their individual losses contain more information about the aggregate realisation, and the conditional mean \(\mathbb{E}[L_i\mid X]\) can react more strongly to changes in \(X\). The covariance-Shapley rule summarises this relationship through a constant coefficient \(k_i^{Sh}\), which captures the average linear exposure of the policyholder to the aggregate loss, but cannot reproduce the full state-dependent conditional response generated by the compound Poisson-lognormal model.

Overall, Scenario B confirms the theoretical interpretation of the Shapley mechanism as a linear benchmark. Once the affine conditional mean assumption is abandoned, the terminal Shapley cost no longer coincides exactly with CMRS. Nevertheless, the covariance-Shapley rule remains close to the conditional mean allocation for a large part of the portfolio and provides a transparent approximation based only on second-order information. The residual discrepancy is mainly driven by exposure heterogeneity and by the non-linear features of the collective risk model.

\subsection{Comparison Across Collective-Risk Scenarios}
\label{subsec:comparison-collective-scenarios}

We now extend the numerical analysis by considering two additional collective-risk specifications. Scenario C introduces dependence among policyholders through a common  random variable $Q$ affecting claim frequencies. Scenario D further enriches the collective model by adding a tail-dependent component. The purpose of these scenarios is to assess how the discrepancy between the Shapley terminal cost and CMRS evolves when moving from independent non-Gaussian losses to dependent and non-linear aggregate-risk structures.

In Scenario C, the number of claims of each policyholder is conditionally Poisson given a common systematic factor 
where \(Q\) is Gamma distributed with mean one. This specification preserves the marginal frequency level while introducing positive dependence among policyholders through a common frequency shock. The dependence generated in this scenario remains approximately linear, in the sense that the common factor affects all policyholders proportionally through their claim intensities.

Scenario D adds a common tail component to the dependent collective-risk model. This component is designed to generate stronger co-movement in adverse aggregate-loss states and to capture non-linear tail effects. Hence, Scenario D represents a more challenging environment for the covariance-Shapley mechanism, since the conditional mean allocation may react non-linearly to large realisations of the aggregate loss.

Table~\ref{tab:scenario-comparison} reports the main aggregate distributional indicators and approximation errors across the four scenarios. 
When dependence is introduced in Scenario C, the coefficient of variation increases from 1 to 1.25 reflecting the additional aggregate variability induced by the common frailty factor. The global RMSE remains of a similar order. However, the policyholder-level errors display slightly higher variability: the upper part of the RMSE distribution remains more dispersed. This suggests that the introduction of a moderate common factor does not radically change the average approximation error, but it increases the heterogeneity of the approximation across policyholders.

The most pronounced differences arise in Scenario D. The tail-dependent model produces a skewness much larger than in the other collective-risk scenarios. The global RMSE increases to \(75.50\), although the mean policyholder-level RMSE has a slight rise to \(48.73\). The relative RMSE also becomes substantially larger in the upper part of the distribution, with the third quartile increasing to \(6.31\). This indicates that non-linear tail effects amplify the deviation between the constant-coefficient Shapley approximation and the fully state-dependent CMRS allocation.

\begin{table}[!h]
\centering
\caption{Comparison across numerical scenarios.}
\label{tab:scenario-comparison}
\resizebox{\textwidth}{!}{
\begin{tabular}{lccccc}
\hline
Scenario
& CV \(X\)
& Skew. \(X\)
& Global RMSE
& Mean RMSE
& 3rd quartile RMSE \\
\hline
Gaussian affine
& \(3.39\) & \(0\) & \(0.92\) & \(0.46\) & \(0.49\)\\

Independent CPLN
& \(1.00\) & \(5.08\) & \(47.50\) & \(26.93\) & \(30.08\)\\

Linear dependent CPLN
& \(1.25\) & \(5.32\) & \(47.59\) & \(26.75\) & \(30.52\)\\

Tail-dependent CPLN
& \(1.11\) & \(8.73\) & \(75.50\) & \(48.73\) & \(36.26\) \\
\hline
\end{tabular}
}
\end{table}

\begin{figure}[!h]
\centering
\includegraphics[width=\textwidth]{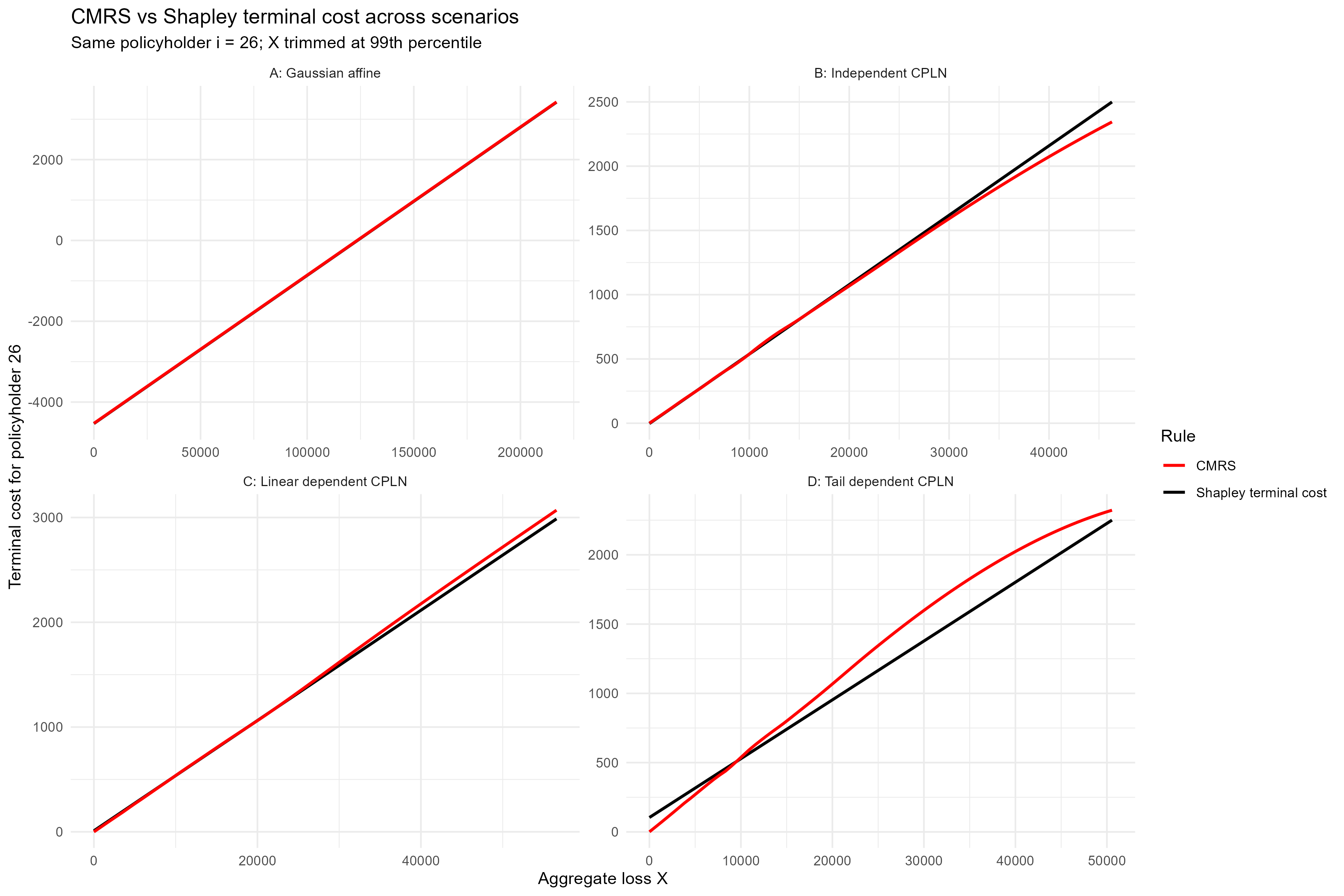}
\caption{CMRS and Shapley terminal cost for the same policyholder across scenarios. }
\label{fig:comparison-single-policyholder}
\end{figure}

Figure~\ref{fig:comparison-single-policyholder} compares the Shapley terminal cost and the CMRS allocation for the same policyholder across the four scenarios. As already observed, in the Gaussian affine benchmark, the two curves are essentially overlapping. In the independent compound Poisson-lognormal model, the Shapley rule remains close to CMRS over most of the distribution, although a gap appears for larger aggregate losses. In the linear dependent scenario, the two curves remain broadly aligned, but the difference becomes larger in extreme cases because the aggregate loss now contains a common systematic component. Finally, in the tail-dependent scenario, the deviation is much more pronounced. The CMRS curve becomes visibly non-linear, whereas the Shapley terminal cost remains affine in \(X\). This highlights the main limitation of the covariance-Shapley rule: it captures average linear exposure to the aggregate loss, but it cannot fully reproduce non-linear conditional responses in the tail.

\begin{figure}[!h]
\centering
\includegraphics[width=\textwidth]{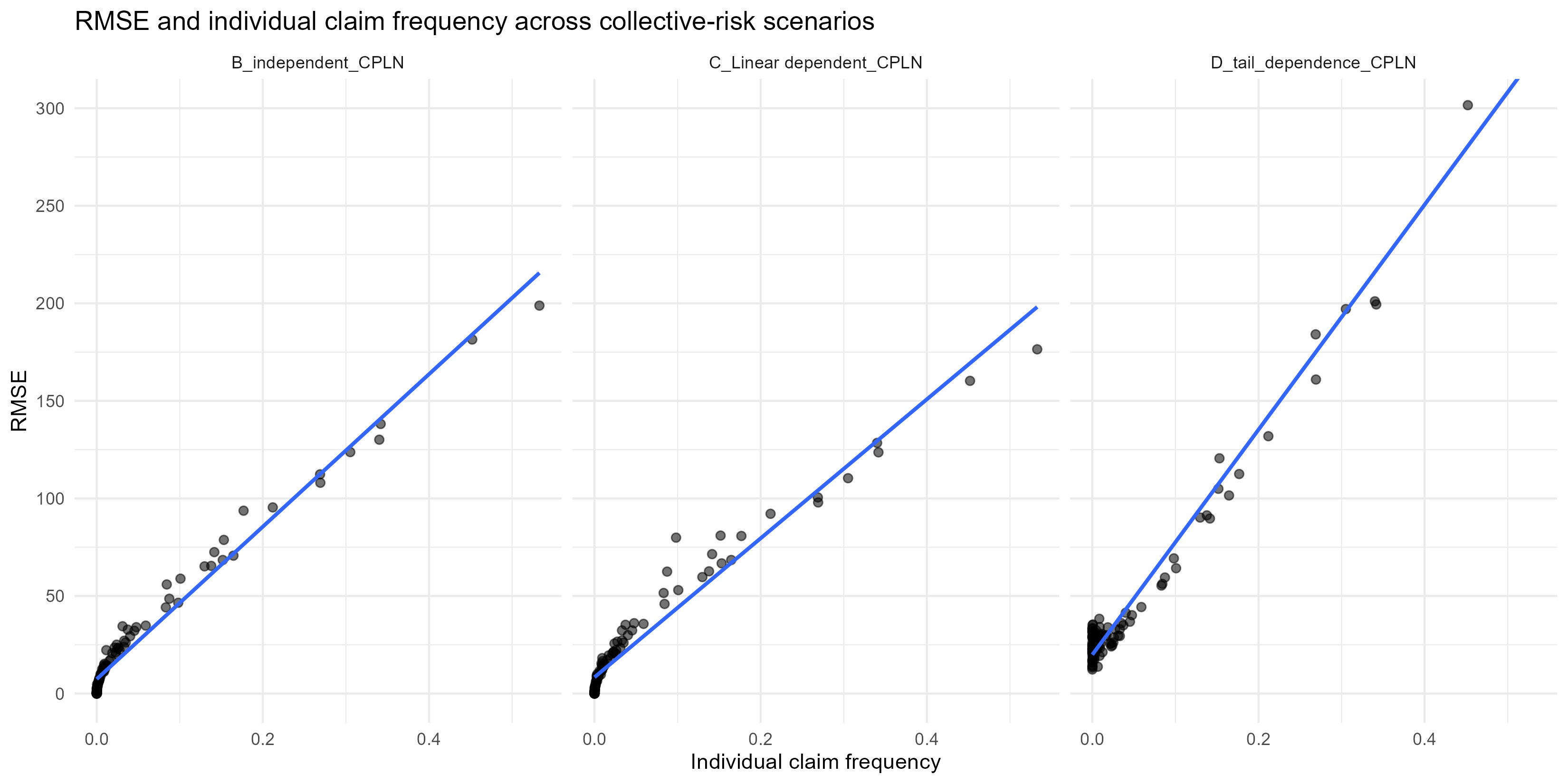}
\caption{Relationship between policyholder-level RMSE and individual claim frequency across collective-risk scenarios.}
\label{fig:comparison-rmse-frequency}
\end{figure}

Figure~\ref{fig:comparison-rmse-frequency} reports the relationship between the policyholder-level RMSE and the individual claim frequency in the three collective-risk scenarios. The positive relationship already observed in the independent case is preserved when dependence and tail effects are introduced. In all scenarios, higher-frequency policyholders tend to exhibit larger absolute RMSE values.
So higher-frequency participants have larger expected losses and contribute more systematically to the aggregate portfolio loss.

The comparison across panels also shows that dependence affects the dispersion of the errors. Scenario C produces a pattern similar to Scenario B, but with somewhat greater variability in the policyholder-level RMSE. This suggests that moderate common-frequency dependence increases heterogeneity across participants without fundamentally changing the linear nature of the approximation. Scenario D, instead, displays a stronger upward shift in the RMSE-frequency relationship. This is consistent with the presence of non-linear tail dependence: the conditional allocation becomes more sensitive to adverse aggregate states, especially for policyholders with larger exposure.

Overall, the comparison across scenarios supports the interpretation of the covariance-Shapley rule as a linear benchmark for CMRS. Under affine Gaussian losses, the two rules coincide at the level of terminal costs. Under independent compound Poisson-lognormal losses, the equivalence no longer holds, but the Shapley rule remains close to the conditional mean allocation for much of the portfolio. Introducing moderate common-frequency dependence increases the variability of the approximation error across policyholders, but does not dramatically alter the average RMSE. By contrast, non-linear tail dependence generates a much larger discrepancy, both in global RMSE and in the policyholder-level distribution of errors. Within the specifications considered here, the largest departures from the Shapley benchmark are associated with non-linear state dependence, especially in the tail of the aggregate loss distribution. This conclusion is model-dependent and should not be interpreted as implying that dependence per se is irrelevant.

\subsection{Conditional Shapley Cashback Rule}
\label{subsec:conditional-shapley-cashback}

We conclude the numerical analysis by illustrating the state-dependent sharing coefficients induced by the conditional cashback representation. The coefficients are expressed in the terminal-cost convention, so that they can be directly compared with the classical covariance-Shapley coefficient. This comparison is useful because it clarifies the link between the Shapley rule and CMRS from an implementation perspective: the former uses a constant sharing coefficient, while the latter can be represented through a coefficient that varies with the realised aggregate-loss state.

\begin{figure}[!h]
\centering
\includegraphics[width=\textwidth]{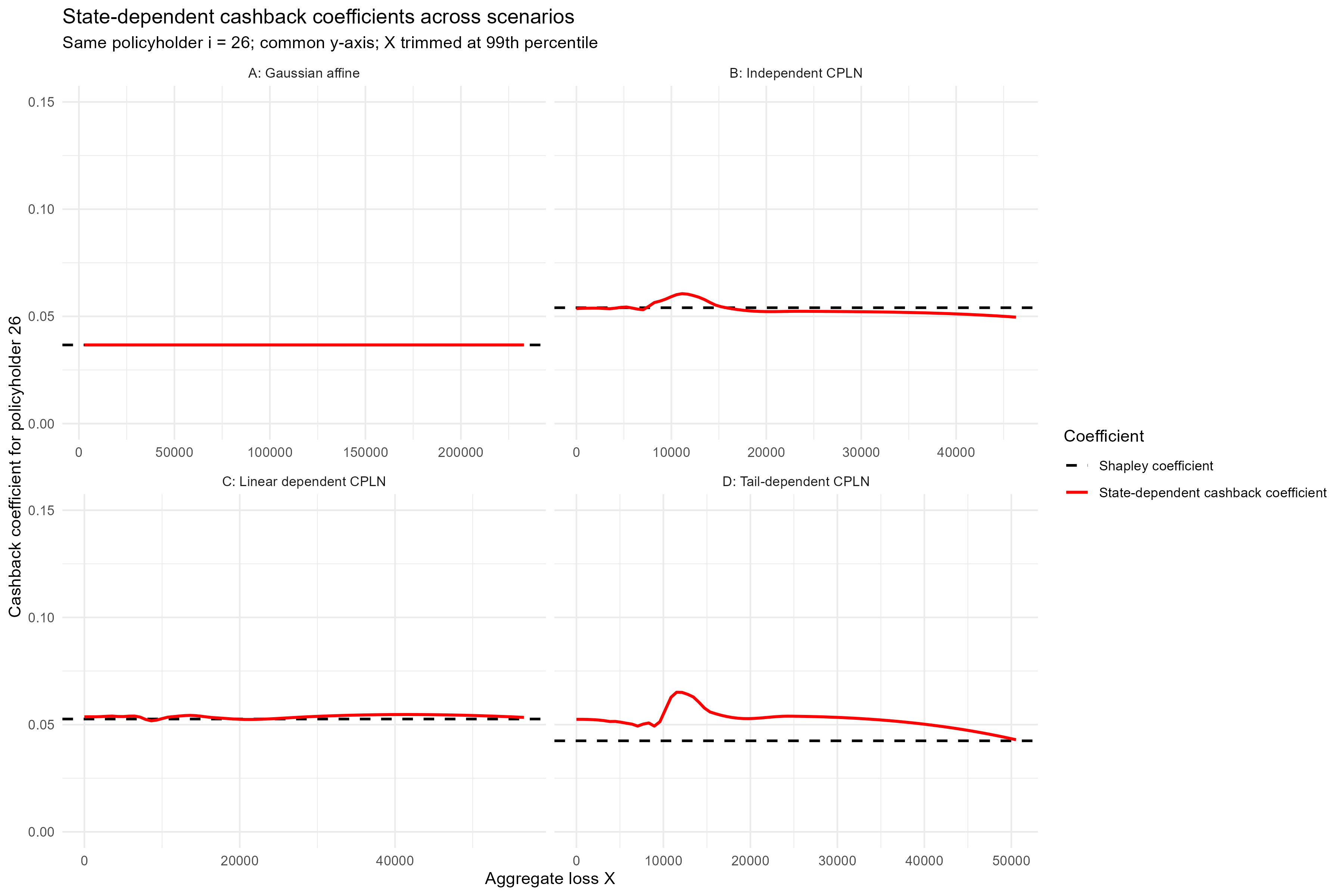}
\caption{State-dependent cashback coefficient for the selected policyholder across scenarios. The dashed line is the constant covariance-Shapley coefficient. The Gaussian panel uses a shifted horizontal axis for display purposes.}
\label{fig:state-dependent-cashback-iA}
\end{figure}

Figure~\ref{fig:state-dependent-cashback-iA} reports the state-dependent cashback coefficient for the same policyholder considered in the previous comparison across scenarios. The dashed black line is the constant Shapley coefficient, while the red curve is the state-dependent coefficient implied by the conditional cashback rule. In the Gaussian affine benchmark, the two coefficients coincide and are constant across the whole range of aggregate losses. This is consistent with the theoretical result that, when conditional expectations are affine, the conditional cashback rule collapses to the classical covariance-Shapley mechanism.

In the independent compound Poisson-lognormal scenario, the state-dependent coefficient is no longer perfectly flat, but it remains close to the Shapley benchmark over most of the aggregate-loss range. The local deviation around intermediate aggregate losses reflects the non-Gaussian and non-linear nature of the collective-risk model, but the overall profile remains relatively stable. This supports the interpretation of the Shapley coefficient as a robust linear benchmark for the conditional cashback coefficient.

A similar pattern is observed in the linear dependent scenario. The introduction of a systematic frequency factor generates dependence among policyholders, but the state-dependent coefficient remains close to the constant Shapley coefficient. The red curve displays only mild fluctuations around the benchmark. Hence, in this specification, dependence alone does not produce a large departure from the constant-coefficient cashback rule. This is consistent with the previous RMSE results, where this model generated slightly higher variability in policyholder-level errors but not a drastic increase in the average discrepancy.

The tail-dependent scenario is different. In this case, the state-dependent coefficient departs more visibly from the constant Shapley benchmark. The coefficient increases in the intermediate-to-high aggregate-loss region and then decreases towards the upper part of the displayed range. This behaviour reflects the non-linear response of the conditional allocation to adverse portfolio states. The Shapley coefficient remains fixed, whereas the conditional cashback coefficient adjusts to the realised state of the portfolio. This provides a direct graphical explanation for the larger discrepancy observed between Shapley terminal costs and CMRS in the tail-dependent model.

\begin{figure}[!h]
\centering
\includegraphics[width=\textwidth]{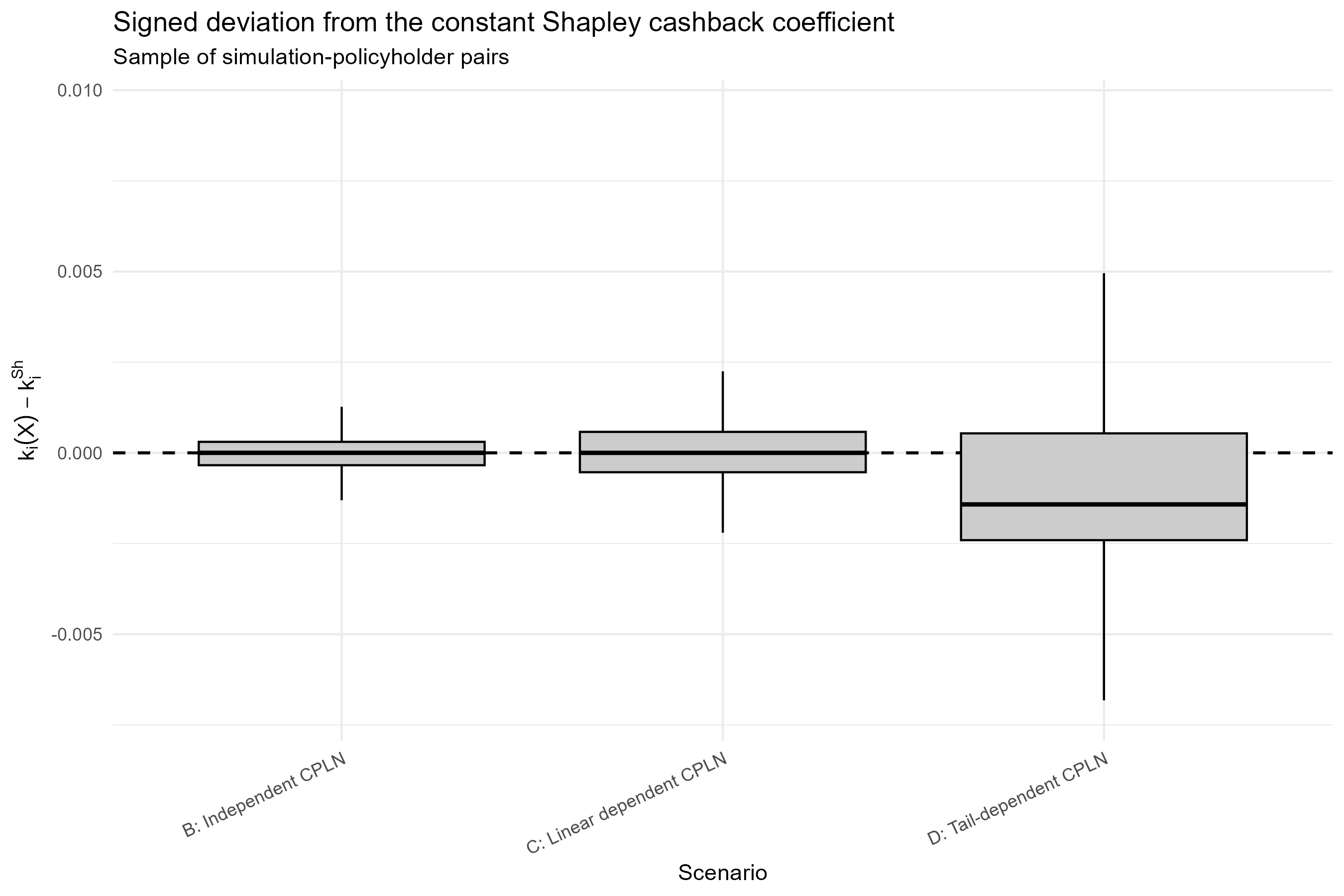}
\caption{Signed deviation of the state-dependent cashback coefficient from the constant covariance-Shapley coefficient. The figure is based on a sample of simulation-policyholder pairs.}
\label{fig:state-dependent-cashback-deviation}
\end{figure}

Figure~\ref{fig:state-dependent-cashback-deviation} complements the previous individual-policyholder view by considering a sample of simulation-policyholder pairs. It reports the signed deviation of the state-dependent coefficient from the corresponding constant Shapley coefficient. The distribution is concentrated around zero in the independent compound Poisson-lognormal scenario, showing that the conditional cashback coefficient is typically close to its constant benchmark. When linear dependence is introduced, the dispersion increases slightly, confirming that the systematic frequency factor introduces some additional variability in the coefficient. However, the median remains close to zero, suggesting that the constant Shapley coefficient still captures the central tendency of the state-dependent rule.

The tail-dependent scenario exhibits the largest dispersion and a more pronounced downward shift in the signed deviations. This indicates that, across the portfolio and across simulated aggregate-loss states, the conditional cashback coefficients are more frequently different from their Shapley counterparts. The wider box and longer whiskers reveal that state dependence is materially stronger when the model includes non-linear tail effects. Therefore, the second graph confirms that the evidence from the selected policyholder is not merely an individual feature, but reflects a broader portfolio-level pattern.

Overall, these results reinforce the interpretation of the covariance-Shapley rule as the constant-coefficient benchmark of a broader conditional cashback mechanism. When the state-dependent coefficients are nearly flat, as in the affine Gaussian benchmark and approximately in the independent and linear dependent collective-risk models, the classical Shapley cashback rule provides a simple and accurate implementation. When the coefficients vary substantially with the aggregate-loss state, as in the tail-dependent scenario, the conditional cashback representation identifies the non-linear adjustment required to reproduce CMRS.

The relevant distinction is therefore not between Shapley and CMRS as competing allocation principles, but between constant and state-dependent implementations of the same residual-sharing logic. The covariance-Shapley rule offers a transparent ex-ante coefficient, while the conditional cashback rule extends this mechanism by allowing the coefficient to adapt to the realised portfolio state.

\section{Conclusion}
\label{sec:conclusion}

This paper clarifies how the covariance-Shapley residual-sharing rule (CSRS) relates to the Conditional Mean Risk Sharing Rule (CMRS) in peer-to-peer insurance: the two are not directly comparable at the level of residual transfers, but only at the level of terminal costs, once ex-ante contributions are accounted for. Once this comparison is made correctly, CSRS is not a competitor to CMRS but its optimal affine restriction: it coincides with CMRS exactly under affine conditional means, and remains its unique best affine approximation in $L^2$ more generally, a property that is, in turn, the restricted counterpart of the quadratic-projection characterisation of CMRS itself.

From a practitioner's standpoint, the results suggest a simple decision rule. When aggregate portfolio dependence is approximately linear, as under elliptical or Gaussian-factor loss models, the covariance-Shapley mechanism is a transparent, contractually implementable proxy for CMRS, requiring only second-moment information and no estimation of conditional-mean functions. When the sign condition $k_i^{Sh}\ge0$ holds for all participants, the resulting allocation is Pareto optimal regardless of affinity. Where non-linear or tail dependence is material and the constant-coefficient approximation is no longer adequate, the state-dependent conditional cashback rule extends the same two-stage P2P architecture to reproduce CMRS exactly, at the cost of replacing a fixed coefficient with a state-dependent one. The numerical analysis quantifies this trade-off across Gaussian, independent, dependent and tail-dependent collective-risk models, and shows that the approximation error is particularly pronounced in the tail-dependent scenario and is therefore more visible in adverse aggregate-loss states.

Overall, the covariance-Shapley rule should be viewed as a second-best mechanism in a precise sense: it solves the same variational problem as CMRS, restricted to a class of contracts that is directly viable for P2P platforms, and it is this restriction, not a different economic principle, that separates it from the CMRS benchmark.

\section*{Competing Interests}
The authors declare none

\vspace{2 cm}
\textbf{Corresponding Author:}\\
\textit{Gabriella Piscopo}\\
Department of Economics and Statistics, University of Naples Federico II\\
gabriella.piscopo@unina.it


\begin{thebibliography}{9}

\bibitem[Abdikerimova and Feng(2022)]{AbdikerimovaFeng2022}
Abdikerimova, S., and Feng, R. (2022).
Peer-to-peer multi-risk insurance and mutual aid.
\emph{European Journal of Operational Research}, 299(2), 735--749.
doi:10.1016/j.ejor.2021.09.017

\bibitem[Blier-Wong(2026)]{BlierWong2026}
Blier-Wong, C. (2026).
A Laplace-based perspective on conditional mean risk sharing.
arXiv:2603.01434.

\bibitem[Blier-Wong et al.(2025)]{BlierWongCossetteMarceau2025}
Blier-Wong, C., Cossette, H., and Marceau, E. (2025).
Efficient evaluation of risk allocations.
\emph{Insurance: Mathematics and Economics}, 122, 119--136.


\bibitem[Boonen and Chiu(2026)]{BoonenChiu2026}
Boonen, T. J., and Chiu, K. L. (2026).
Peer-to-peer risk-sharing schemes with heterogeneity 
and infinite-mean losses.
\textit{North American Actuarial Journal},
30(3), 679--700.
doi:10.1080/10920277.2026.2612751.


\bibitem[Borch(1962)]{Borch1962}
Borch, K. (1962).
Equilibrium in a reinsurance market.
\emph{Econometrica}, 30(3), 424--444.

\bibitem[Clemente et al.(2023)]{CLP2023}
Clemente, G.~P., Levantesi, S., and Piscopo, G. (2023).
Optimal cashback in a cooperative framework for peer-to-peer insurance coverages.
\emph{Annals of Operations Research}.

\bibitem[Clemente et al.(2024)]{CLP2024}
Clemente, G.~P., Levantesi, S., and Piscopo, G. (2024).
Risk sharing rule and safety loading in a peer-to-peer cooperative insurance model.
\emph{Decisions in Economics and Finance}.

\bibitem[Clemente et al.(2026)]{CLP2026}
Clemente, G.~P., Levantesi, S., and Piscopo, G. (2026).
Shapley risk sharing in peer-to-peer insurance.
\emph{Decisions in Economics and Finance}.
doi:10.1007/s10203-026-00569-6

\bibitem[Clemente and Marano(2020)]{ClementeMarano2020}
Clemente, G.~P., and Marano, P. (2020).
The broker model for peer-to-peer insurance: An analysis of its value.
\emph{The Geneva Papers on Risk and Insurance -- Issues and Practice}, 45(3), 457--481.
doi:10.1057/s41288-020-00165-8

\bibitem[Denuit(2020)]{Denuit2020}
Denuit, M. (2020).
Investing in your own and peers' risks: The simple analytics of P2P insurance.
\emph{European Actuarial Journal}, 10(2), 335--359.
doi:10.1007/s13385-020-00238-x

\bibitem[Denuit and Dhaene(2012)]{DD2012}
Denuit, M., and Dhaene, J. (2012).
Convex order and comonotonic conditional mean risk sharing.
\emph{Insurance: Mathematics and Economics}, 51(2), 265--270.

\bibitem[Denuit and Robert(2021a)]{DenuitRobert2021a}
Denuit, M., and Robert, C.~Y. (2021a).
Risk sharing under the dominant peer-to-peer property and casualty insurance business models.
\emph{Risk Management and Insurance Review}, 24(2), 181--205.

\bibitem[Denuit and Robert(2021b)]{DenuitRobert2021b}
Denuit, M., and Robert, C.~Y. (2021b).
From risk sharing to pure premium for a large number of heterogeneous losses.
\emph{Insurance: Mathematics and Economics}, 96, 116--126.
doi:10.1016/j.insmatheco.2020.11.006

\bibitem[Denuit et al.(2022)]{DDR2022}
Denuit, M., Dhaene, J., and Robert, C.-Y. (2022).
Risk-sharing rules and their properties, with applications to peer-to-peer insurance.
\emph{Journal of Risk and Insurance}, 89(3), 615--667.

\bibitem[Denuit and Robert(2023)]{DenuitRobert2023}
Denuit, M., and Robert, C.~Y. (2023).
From risk reduction to risk elimination by conditional mean risk sharing of independent losses.
\emph{Insurance: Mathematics and Economics}, 108, 46--59.
doi:10.1016/j.insmatheco.2022.11.003

\bibitem[Denuit et al.(2025)]{DDGR2025}
Denuit, M., Dhaene, J., Ghossoub, M., and Robert, C.~Y. (2025).
Comonotonicity and Pareto optimality, with application to collaborative insurance.
\emph{Insurance: Mathematics and Economics}, 120, 1--16.

\bibitem[Jiao et al.(2023)]{JiaoKouLiuWang2023}
Jiao, Z., Kou, S., Liu, Y., and Wang, R. (2023).
An axiomatic theory for anonymized risk sharing.
arXiv preprint arXiv:2208.07533.

\bibitem[Landsberger and Meilijson(1994)]{LM1994}
Landsberger, M., and Meilijson, I. (1994).
Co-monotone allocations, Bickel-Lehmann dispersion and the Arrow-Pratt measure of risk aversion.
\emph{Annals of Operations Research}, 52(2), 97--106.

\bibitem[Shapley(1953)]{Shapley1953}
Shapley, L.~S. (1953).
A value for n-person games.
In H.~W. Kuhn and A.~W. Tucker (Eds.), \emph{Contributions to the Theory of Games II}.
Princeton University Press.
\end{thebibliography}
\end{document}